\documentclass[%
twocolumn,
reprint,
amsmath,amssymb,
aps,
prb
]{revtex4-2}

\usepackage{graphicx}
\usepackage{dcolumn}
\usepackage{bm}
\usepackage{hyperref}
\usepackage[normalem]{ulem} 

\hypersetup{
	colorlinks=true,
	linkcolor=blue,
	filecolor=magenta,      
	urlcolor=blue,
	citecolor=blue,
	anchorcolor=blue,
}

\begin{document}
	
	
	

 \title{Fractionalized Low and High Energy Excitations in Trimerized Spin-1/2 Chains}
	
	\author{Snehasish Sen}
	
	\author{Sudhansu S. Mandal}
	
	\affiliation{
		Department of Physics, Indian Institute of Technology, Kharagpur, West Bengal 721302, India
	}%

	\date{\today}

	\begin{abstract}
		In a recent paper [DOI:\href{https://doi.org/10.1103/ztr7-yvyb}{10.1103/ztr7-yvyb}], we have reported a theoretical investigation of a trimerized spin-1/2 antiferromagnetic chain with periodic sequence of couplings $J_1$--$J_1$--$J_2$, ($J_1>J_2$), realized in Na$_2$Cu$_3$Ge$_4$O$_{12}$. We here report a similar investigation in another periodic sequence of couplings $J_2$--$J_1$--$J_2$ relevant for Cu$_3$(P$_2$O$_6$OH)$_2$ compound, perform a comparative study with the former, and calculate a few more scattering spectra having experimental consequences for both the systems. We derive a low-energy effective Hamiltonian  which is found to be antiferromagnetic Heisenberg interaction in a chain of composite spin-1/2 of the lowest energy eigenstates of a trimer. These lowest energy spin-1/2 eigenstates of a trimer are different for these two sequences of trimerized chains. The low energy excitations are spinons of trimer spins {\it a la} Bethe Ansatz solution of antiferromagnetic spin-1/2 chain. The higher energy fractional excitations together with these spinons, that may be probed by inelastic neutron scattering and direct resonant inelastic x-ray scattering experiments, are also obtained by calculating dynamical spin structure factor within a self-consistent mean-field approach for the full Hamiltonian {\it via} Jordan-Wigner transformation.
		The magnetization as a function of applied magnetic field exhibiting a plateau at 1/3 magnetization per spin is obtained for both models, consistent with experiments. We further calculate specific heat, magnetic susceptibility, indirect resonant inelastic x-ray scattering and Raman scattering spectra that are experimentally verifiable for accessing both low and high energy excitations.

	\end{abstract}

	\maketitle

	\section{Introduction}\label{sec:introduction}
	
	Quantum spin liquid (QSL)\cite{Balents2010,Savary_2017,Zhou2017,Wen2017,Knolle2019,Broholm2020} is a highly entangled quantum state of matter without long-range order in low-dimensional lattices of quantum spins in insulating systems. Frustrations induced by lattice geometry\cite{ANDERSON1973,Yang1993}, non-identical interactions across nearest neighbor bonds\cite{KITAEV2006,Jackeli2009}, and interactions beyond nearest neighbors\cite{Shastry1981}  may give rise to this quantum state in two dimensional lattices. Reduced dimensionality induced quantum fluctuations\cite{Mermin1966} in spin chains for nearest neighbor only antiferromagnetic Heisenberg interaction gives rise to QSL as well. One of the key features of QSL is the emergence of fractional excitations such as spinons. The  Bethe ansatz solution\cite{Bethe1931,Hulthen1938} pioneers of predicting fractional spinon excitations in Heisenberg spin-1/2 chain.
	 Cloizeaux and Pearson\cite{Cloizeaux1962} exactly calculated the dispersion relation of a spinon. Spin excitation in a Heisenberg spin-1/2 chain dissociates into two deconfined spinons forming a band of two-spinon continuum\cite{Yamada1969}. This spinon band has been observed in several experiments\cite{Tennant1995,Lake2005,Lake2010,Zaliznyak2004,Mourigal2013}.

 Heisenberg spin chain with nonuniform but periodic sequence of exchange interaction $J_1$--$J_1$--$J_2$, $(J_2 <J_1)$, is predicted in numerical simulations\cite{Cheng2022,Bera2022,Cheng2024,Prabhakar2025,Li2025} to have 
 richer fractional excitations: low energy spinons, and higher energy `doublons' and `quartons' as the composite spin of a trimer. This sequence  closely follows the exchange interaction in Na$_2$Cu$_3$Ge$_4$O$_{12}$ compound\cite{Bera2022,Yasui2014,Mo2006}. In a recent paper\cite{Sen2026}, we have shown an exact low energy Hamiltonian as effective Heisenberg interaction between nearest neighbor trimers with their composite spins of lowest energy. Bethe ansatz solution of this effective Hamiltonian provides two-spinon continuum at low energies. High as well as low energy excitations are further obtained with satisfactorily high accuracy {\it via} a self-consistent mean-field approach to Jordan-Wigner transformed\cite{Jordan1928} Hamiltonian.  Recently Cu$_3$(P$_2$O$_6$OH)$_2$ compound\cite{Hase2006} has been synthesized for
  another variant of trimerized spins with sequence of interaction $J_2$--$J_1$--$J_2$, $(J_2 < J_1)$. Numerical simulations\cite{Pal2025} for this sequence of interaction between neighboring spins also predict spinons, doublons and quartons like excitations. In this paper, we employ same highly accurate mean-field approach developed previously by us for calculating several quantities that can be experimentally tested. We compare  all the calculated quantities with the same for former sequence of interaction, and also compare with previous experimental and numerical results, whatever available in literature.

	We here consider a spin-1/2 chain with sequence of interaction strengths $J_2$--$J_1$--$J_2$ (Fig.~\ref{fig:schematic}(b)) with $J_2 < J_1$. The trimer unit cell in this sequence corresponds to three spins with two bonds of interaction strengths $J_1$ and $J_2$ between them. In contrast, two bonds have identical strengths of interaction $J_1$ for the sequence $J_1$--$J_1$--$J_2$
	(Fig.~\ref{fig:schematic}(a)). Although in both cases, the trimer ground state is doubly degenerate and of composite spin-1/2, their eigenstates are different as they depend on the ratio $J_2/J_1$ for the former. We obtain effective low energy Hamiltonian for both cases as Heisenberg interactions of their respective spin-1/2 eigenstates of the lowest energies. Both provide low-energy spectra of two-spinons continuum of their respective composite spins. We next perform Jordan-Wigner transformation\cite{Jordan1928} followed by a self-consistent mean-field solution of the full Hamiltonian for understanding low as well as high energy excitations on a single footing. We obtain three fermionic bands reflecting three sub-lattice degrees of freedom. At zero magnetic field, the ground state defined by the filled fermionic states up to zero energy, {\it i.e.}, the fully filled lowest energy band and half-filled middle band corresponds to zero magnetization $(M=0)$. The ground state energy corresponding to this ground state is comparable to the same predicted in Bethe Ansatz\cite{Bethe1931,Hulthen1938} for the low energy effective Hamiltonian. With the application of magnetic field, magnetization gradually increases with the filling of more and more number of states up to zero energy. However, for a range of magnetic field, magnetization remains unchanged, forming a plateau at 1/3 magnetization per spin when the chemical potential at zero energy remains within the energy gap between the middle and the top-most bands.  We calculate temperature dependencies of magnetic susceptibility and specific heat at zero magnetic field using the fermionic probability of occupying and unoccupying the eigen energies of these three bands.

	As previously mentioned, the ground state at zero magnetic field corresponds to the fully filled lowest and the half-filled middle band of fermions. This may be identified with Bethe ansatz ground state\cite{Bethe1931,Hulthen1938} of composite spin-1/2 states which describe the degenerate ground states of a single trimer.  We calculate dynamical spin structure factor by considering single particle-hole excitation over the ground state. This gives rise to three excitation bands separated by energy gaps. The lowest excitation band is identified with two-spinon continuum\cite{Yamada1969}, where a pair of deconfined spinons are created for a composite spin-1/2 state that  defines the ground state of a single trimer. The next higher energy excitation band can be associated with doublon band introduced earlier\cite{Cheng2022,Bera2022}, where a pair of doublons are created for another composite spin-1/2 state of higher energy as an eigenstate of a single trimer.  
	Similarly, the excitation band of highest energy may be associated with quarton excitations\cite{Cheng2022,Bera2022} where a single trimer's ground state with $S_z=-1/2$ changes to $S_z=+1/2$ state of the spin-3/2 eigenstate of a trimer. These excitation spectra are amenable to being verified in inelastic neutron scattering\cite{Bera2022} and direct resonant inelastic x-ray scattering (RIXS) experiments.

	A pair of particle-hole excitation processes together with a single particle-hole excitation process are detectable in Raman scattering and indirect RIXS experiments. Momentum transfer does (does not) occur in RIXS (Raman scattering) experiment. We calculate intensity profiles for both types of experiments. While many different types of excitations are possible for these processes over the ground state configuration, we find only five distinguishable Raman intensity peaks at different frequency shifts, because frequency shifts for more than one type of excitation are almost same. These five peaks are also reflected in indirect RIXS profile as five different bands.

	The rest of the paper is organized as follows. In Section~\ref{sec:model}, we  describe the Hamiltonian for both $J_1$--$J_1$--$J_2$ and $J_2$--$J_1$--$J_2$ trimer models. We then derive the effective low-energy Hamiltonian for both the  models.
	Following Bethe Ansatz\cite{Bethe1931,Hulthen1938}, we obtain dispersion relations of lower and upper bounds of two-spinon continuum band.
	In section \ref{sec:mean_field}, we perform Jordan-Wigner transformation\cite{Jordan1928} for converting full spin-Hamiltonian into a fermionic Hamiltonian followed by a self-consistent mean-field for obtaining three fermionic bands that reflect three sublattices in the periodic array of interaction strengths.
	In section \ref{sec:thermodynamic_response}, we calculate specific heat and magnetic susceptibility at finite temperatures with zero field by exploiting  the probabilities of occupancy and vacancy of the fermionic states.  Variation of magnetization with the application of magnetic field, $h$, is calculated in section \ref{sec:magnetization} where we see the formation of magnetization plateau at 1/3 per spin. A phase diagram for the magnetization plateau is obtained in the parameter space of $h/J_1$ and $J_2/J_1$.
	 Section~\ref{sec:excitations} has been devoted to discussing the possible spin excitations in the trimer models by calculating the dynamical spin structure factors using single particle-hole excitations within the fermionic bands. 
	 In Section~\ref{sec:raman_intensity}, the Raman operator for the spin trimer chain is introduced, and thereafter we discuss the possible single particle-hole or a pair of particle-hole excitations that contribute to the Raman scattering intensity. Indirect RIXS spectra have been calculated using similar single particle-hole and a pair of particle-hole excitation processes in section \ref{sec:RIXS} that reflect five bands associated with five distinguishable intensity peaks in Raman spectra.
	 We summarize our results and give possible experimental implications to our work in Section~\ref{sec:conclusion}.

  Appendix~\ref{app:raman_intensity} shows the detailed derivation of the Raman operator within the Loudon-Fleury approach\cite{Fleury1968}. Detailed calculation of the RIXS operator in terms of the fermion operators has been provided in Appendix~\ref{app:rixs_operator}.

	\section{Spin Models}\label{sec:model}

\begin{figure}[h]
		\centering    
		\includegraphics[width = \linewidth]{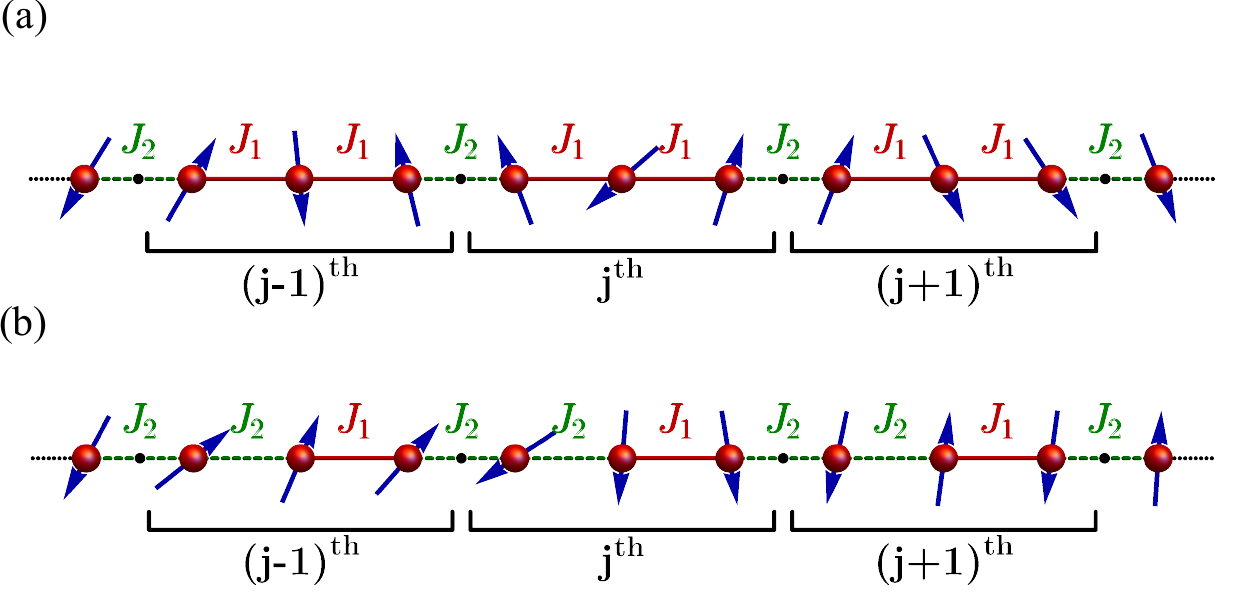}    
		\caption{A schematic of spin-1/2 chain. Solid (Dashed) bonds denote strong (weak) bond strength. $(j-1)$-th, $j$-th, and $(j+1)$-th trimer unit cells have been shown. (a) Trimer unit cell with uniform exchange interaction in the $J_1$--$J_1$--$J_2$ trimer model. (b) Three spins connected by unequal exchange interaction form an unit cell in the $J_2$--$J_1$--$J_2$ spin trimer model.}\label{fig:schematic}
	\end{figure}

	 The periodic sequence of interaction strengths $J_1$--$J_1$--$J_2$ with $J_1>J_2>0$ is schematically shown in Fig.~\ref{fig:schematic}(a). The corresponding model Hamiltonian may be written as
	\begin{eqnarray}\label{eq:full_hamiltonian_J1-J1-J2}
			{\cal H}_{\rm I} &=& \sum_{j = 1}^{N}\Big[  J_1\Big( \vec{S}_{j,1}\cdot\vec{S}_{j,2}+\vec{S}_{j,2}\cdot\vec{S}_{j,3}\Big)
			+ J_2 \vec{S}_{j,3}\cdot\vec{S}_{j+1,1}\Big] \nonumber \\
	\end{eqnarray}
	where $\vec{S}_{j,\lambda}(\lambda = 1,2,3)$ is the spin operator at the $j$-th trimer and $\lambda$-th sublattice. Similarly, the periodic sequence of interaction strength given by $J_2$--$J_1$--$J_2$ shown schematically in Fig.~\ref{fig:schematic}(b) is represented by the Hamiltonian
	\begin{eqnarray}\label{eq:full_hamiltonian_J2-J1-J2}
			{\cal H}_{\rm II} &=& \sum_{j = 1}^{N}\Big[  \Big(J_2 \vec{S}_{j,1}\cdot\vec{S}_{j,2}+J_1\vec{S}_{j,2}\cdot\vec{S}_{j,3}\Big)
			+ J_2 \vec{S}_{j,3}\cdot\vec{S}_{j+1,1}\Big] \, . \nonumber \\
	\end{eqnarray}
   Hitherto, we refer to the respective models as I and II. The choice of the unit cell in either case is made by accommodating the stronger bond in it. The terms within the parentheses in Eqs.~\eqref{eq:full_hamiltonian_J1-J1-J2} and \eqref{eq:full_hamiltonian_J2-J1-J2} correspond to intra-trimer terms $H^j_{\rm I}$ and $H^j_{\rm II}$ respectively. The remaining terms are inter-trimer interaction Hamiltonians $H^{j,j+1}_{\rm I}$ and $H^{j,j+1}_{\rm II}$ respectively.

  \subsection{Eigenstates of Intra-Trimer Hamiltonian} 
   
 Diagonalization of $H^j_{\rm I}$ yields: (i) Degenerate ground states for spin-1/2 doublet (denoted by spin $\vec{d}_{\rm I}$) given by $\vert 0_+\rangle_{\rm I} = \frac{1}{\sqrt{6}}\left( \vert \uparrow\uparrow \downarrow\rangle - 2 \vert\uparrow \downarrow\uparrow\rangle +\vert \downarrow\uparrow \uparrow \rangle \right)$ and $\vert 0_-\rangle_{\rm I} = \frac{1}{\sqrt{6}}\left( \vert \downarrow\downarrow \uparrow\rangle - 2 \vert \downarrow     \uparrow\downarrow\rangle + \vert\uparrow\downarrow \downarrow \rangle \right)$ having energy, $\epsilon^0_{\rm I} = -J_1$;
 (ii) Degenerate states for another spin-1/2 doublet (denoted by spin $\vec{D}_{\rm I}$) given by $\vert 1_+\rangle_{\rm I} = \frac{1}{\sqrt{2}}\left( \vert \uparrow\uparrow \downarrow\rangle -\vert \downarrow\uparrow \uparrow \rangle \right)$ and $\vert 1_-\rangle_{\rm I} = \frac{1}{\sqrt{2}}\left( \vert \downarrow\downarrow \uparrow\rangle - \vert\uparrow\downarrow \downarrow \rangle \right)$ having energy, $\epsilon^1_{\rm I} = 0$; (iii) Degenerate states for spin-3/2  quartet  (denoted by $\vec{Q}_{\rm I}$) given by $\vert \uparrow \uparrow \uparrow\rangle$, $\vert \downarrow\downarrow\downarrow \rangle$, $\frac{1}{\sqrt{3}}\left( \vert \uparrow\uparrow \downarrow\rangle +  \vert\uparrow \downarrow\uparrow\rangle +\vert \downarrow\uparrow \uparrow \rangle \right)$, and $ \frac{1}{\sqrt{3}}\left( \vert \downarrow\downarrow \uparrow\rangle + \vert \downarrow \uparrow\downarrow\rangle + \vert\uparrow\downarrow \downarrow \rangle \right)$ having energy $\epsilon^2_{\rm I} = J_1/2$.

 In case of model-II, there is an ambiguity for the choice of trimers with periodicity: (i) two unequal coupling strengths $J_2$ and $J_1$ and (ii) two equal coupling strengths $J_2$ and $J_2$. The latter choice is same as model-I with the exchange of coupling strengths $J_1\longleftrightarrow J_2$. However, this will not be the right choice for separating low-energy dynamics as $J_2 <J_1$ (see section \ref{sec:effective_hamiltonian}). Therefore, we rule out the latter choice and consider the first choice only. Two types of lower energy doublets in model-I get mixed to form renormalized doublets as a function of $\gamma = J_2/J_1$ in model-II. First, lowest energy spin-1/2 degenerate doublet (denoted by spin $\vec{d}_{\rm II}$) with energy $\epsilon^0_{\rm II} = -\frac{J_1}{4} \left[ 1+\gamma + 2 \sqrt{1-\gamma + \gamma^2} \right]$ are represented by 
 $\vert 0_+\rangle_{\rm II} = \frac{1}{2\sqrt{A_+^2-A_+ +1}} \Big[ \sqrt{3} A_+ \vert 0_+\rangle_{\rm I}  + (A_+ -2) \vert 1_+\rangle_{\rm I} \Big]$ and 
 $\vert 0_-\rangle_{\rm II} = \frac{1}{2\sqrt{A_+^2-A_+ +1}} \Big[\sqrt{3} A_+ \vert 0_-\rangle_{\rm I}  + (A_+ -2) \vert 1_-\rangle_{\rm I} \Big]$. Second, 
 next higher energy spin-1/2 degenerate doublet (denoted by spin $\vec{D}_{\rm II}$) with energy $\epsilon^1_{\rm II} = -\frac{J_1}{4} \left[ 1+\gamma - 2 \sqrt{1-\gamma + \gamma^2} \right]$ are represented by 
 $\vert 1_+\rangle_{\rm II} = \frac{1}{2\sqrt{A_-^2-A_- +1}} \Big[ \sqrt{3} A_- \vert 0_+\rangle_{\rm I}  + (A_- -2) \vert 1_+\rangle_{\rm I} \Big]$ and 
 $\vert 1_-\rangle_{\rm II} = \frac{1}{2\sqrt{A_-^2-A_- +1}} \Big[\sqrt{3} A_- \vert 0_-\rangle_{\rm I}  + (A_- -2) \vert 1_-\rangle_{\rm I} \Big]$, where $A_\pm = \gamma \pm \sqrt{1-\gamma +\gamma^2}$. The spin-3/2 eigenstates of model-II are identical to model-I with different eigen energy $\epsilon_{\rm II}^2 = \frac{J_1}{4}(1+\gamma)$.

	\subsection{Low energy Inter-Trimer Interaction}\label{sec:effective_hamiltonian}
	
	{\it Model-}I: The effective {\it low-energy} Hamiltonian for $N$ trimers is found in Ref.~\onlinecite{Sen2026} as    	
	\begin{equation}\label{eq:H_effective_low_J1-J1-J2}
		{\cal H}_{{\rm I},\rm eff}^{\rm low} = N\epsilon^0_{\rm I} + \frac{4}{9} J_2 \sum_{j=1}^N \vec{d}_{{\rm I},j} \cdot \vec{d}_{{\rm I},j+1}
	\end{equation}  
    where the first term is the self energies of the trimers and the second term is the effective Heisenberg interaction between consecutive trimers with $\vec{d}_{{\rm I}}$ spin states, producing an effective chain of the spin-1/2 trimers. Following conventional Bethe Ansatz solution\cite{Cloizeaux1962,Yamada1969} of the Heisenberg model of spin-1/2 chain, we readily find the low energy excited states as two spinon-continuum (corresponding to trimer spins) bounded by the dispersions,	
	\begin{eqnarray}
		\omega_{{\rm I},l} &=& \frac{2\pi}{9} J_2 \vert \sin (3q) \vert  \label{eq:dispersion_lower_J1-J1-J2} \\
		\omega_{{\rm I},u} &=& \frac{4\pi}{9} J_2 \vert \sin (3q/2) \vert \label{eq:dispersion_higher_J1-J1-J2} \, .
	\end{eqnarray}  
	 As estimated in Ref.~\onlinecite{Sen2026}, this low-energy description is valid for an upper bound in $\gamma$, {\it i.e.}, $\gamma < 9/(4\pi)$. This has been roughly estimated by equating the maximum excitation energy in $\omega_{{\rm I},u}$ with the energy difference between two lowest energy states of a single trimer, {\i.e.}, $\epsilon^1_{\rm I} - \epsilon^0_{\rm I}$.

	{\it Model-}II: Following the procedure mentioned in Ref.~\onlinecite{Sen2026}, we obtain the low-energy effective Hamiltonian for model-II as
	\begin{equation}\label{eq:H_effective_low}
		{\cal H}_{\rm II, eff}^{\rm low} = N\epsilon^0_{\rm II} + J_{\rm eff} \sum_{j=1}^N \vec{d}_{{\rm II},j} \cdot \vec{d}_{{\rm II},j+1}
	\end{equation}
	where effective Heisenberg interaction strength between consecutive trimers is found as 
	\begin{equation}\label{eq:J_eff}
		J_{\rm eff} = \frac{1+\gamma^3 -(1-4\gamma +\gamma^2)\sqrt{1-\gamma+\gamma^2}}{9(1-\gamma+\gamma^2)^{3/2}} J_2 \, .
	\end{equation}
	Within the real-space renormalization group approach, $J_{\rm eff}$ for $\gamma = 0.27$ is estimated in Ref.~\cite{Pal2025} to be $0.16 J_2$ which is almost identical to the value obtained from its expression in Eq.~\eqref{eq:J_eff}.
  Lower and upper bounds of two-spinon (for trimer spin) continuum for model-II will thus respectively be
	\begin{eqnarray}
		\omega_{{\rm II},l} &=& \frac{\pi J_{\rm eff}}{2} \vert \sin (3q) \vert  \label{eq:dispersion_lower} \\
		\omega_{{\rm II},u} &=& \pi J_{\rm eff} \vert \sin (3q/2) \vert \label{eq:dispersion_higher} \,.
	\end{eqnarray}
	We note that, as for model-I, the periodicity in these dispersion relations is one-third of the same for conventional Heisenberg spin-1/2 chain.

	\begin{figure}[h]
		\centering      
		\includegraphics[width = \linewidth]{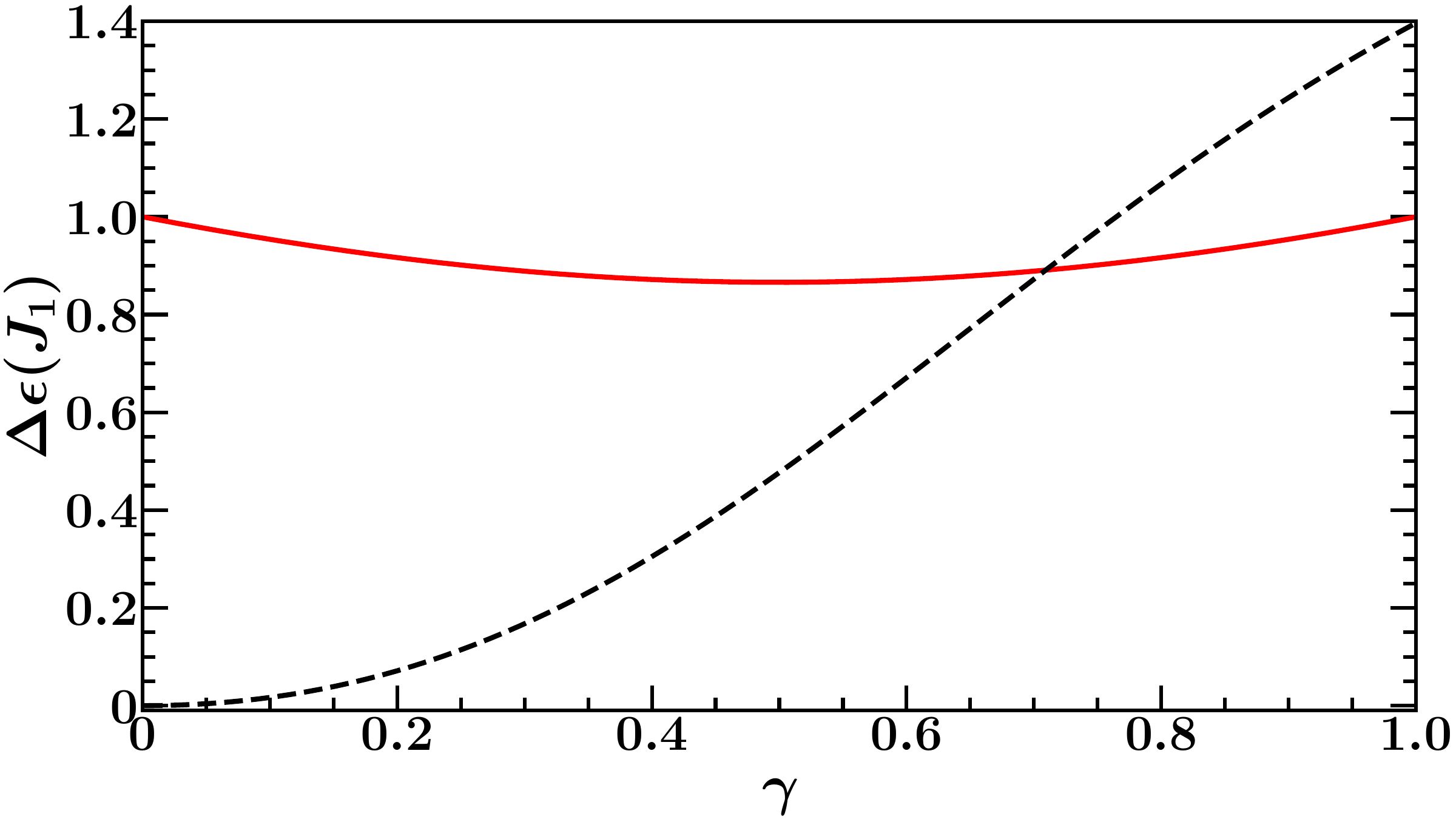}
		\caption{Variation of $(\Delta \epsilon)_1 = (\epsilon^{1}_{\rm II}-\epsilon^{0}_{\rm II})$ (solid line), $(\Delta\epsilon)_2 = \pi J_{\rm eff}$(dashed line) as a function of $\gamma$. At $\gamma \approx 0.7$, the latter exceeds the former.} \label{fig:gamma_limit}     
	\end{figure}

	In Fig.~\ref{fig:gamma_limit}, we show the variation of maximum excitation energy of spinons, {\it i.e.}, $\pi J_{\rm eff}$ and energy difference between two lowest energy eigenstates of a single trimer, {\it i.e.}, $\epsilon^{1}_{\rm II}-\epsilon^{0}_{\rm II}$ as a function of $\gamma$. As the former exceeds latter for $\gamma \approx 0.7$, the low-energy description is valid only for $\gamma \lesssim 0.7$.

	\section{Jordan-Wigner transformation and Self-consistent Mean field}\label{sec:mean_field}

	In the previous section, we have described low-energy Hilbert space of the model Hamiltonians in Eqs.~\eqref{eq:full_hamiltonian_J1-J1-J2} and \eqref{eq:full_hamiltonian_J2-J1-J2}. For accessing both low and high energy excitations, we perform 
	Jordan-Wigner transformation\cite{Jordan1928} in Eqs.~\eqref{eq:full_hamiltonian_J1-J1-J2} and \eqref{eq:full_hamiltonian_J2-J1-J2}, followed by a self-consistent mean field approximation for the resultant fermionic interactions. As presented in Ref.~\onlinecite{Sen2026}, this mean field approximation is sufficiently good in reproducing low-energy excitation obtained in an independent low-energy description and also  predicting higher energy excitations. We, here too, perform a similar mean field treatment in model-II for obtaining both low and high energy excitations.

	 The Jordan-Wigner transformations are given by $S_{j,\lambda}^{+} = S_{j,\lambda}^x + i S_{j,\lambda}^y = c_{j,\lambda}^{\dagger}U_{j,\lambda}^{\dagger}$, $S_{j,\lambda}^{-} = S_{j,\lambda}^x - i S_{j,\lambda}^y = U_{j,\lambda}c_{j,\lambda}$ and $S_{j,\lambda}^{z} = c_{j,\lambda}^{\dagger}c_{j,\lambda}-\frac{1}{2}$, where	
	\begin{eqnarray}
	&&	U_{j,\lambda} = \exp\Big[i \pi \sum_{l = 1}^{j-1}\sum_{\lambda'=1}^3 c_{l,\lambda'}^{\dagger}c_{l,\lambda'} \Big] \nonumber \\
		&& \times \Big(\delta
		_{\lambda ,1} + e^{i\pi c_{j,1}^\dagger c_{j,1}} \delta_{\lambda,2} +e^{i\pi ( c_{j,1}^\dagger c_{j,1}+ c_{j,2}^\dagger c_{j,2} )}\delta_{\lambda, 3} \Big)  
	\end{eqnarray}
	and the fermionic operators obey the anti-commutation relation $\{ c_{j,\lambda},c_{j',\lambda'}^\dagger\} = \delta_{jj'}\delta_{\lambda\lambda'}$, $\{ c_{j,\lambda},c_{j',\lambda'}\} = \{ c_{j,\lambda}^\dagger,c_{j',\lambda'}^\dagger\} =0$. Thereafter, the Jordan-Wigner transformed Hamiltonian undergoes Fourier transformation as $c_{j,\lambda} = \frac{1}{\sqrt{N}}\displaystyle\sum_{k} a_{k,\lambda}e^{-i k j}$ with the normalization $\sum_{j=1}^N e^{i(k-k')j} = N\delta_{kk'}$, where the momentum space fermionic operators $a_{k,\lambda}$ also satisfy anticommutation relations $\{ a_{k,\lambda},a_{k',\lambda'}^\dagger\} = \delta_{kk'}\delta_{\lambda\lambda'}$, $\{ a_{k,\lambda},a_{k',\lambda'}\} = \{ a_{k,\lambda}^\dagger,a_{k',\lambda'}^\dagger\} =0$. As described in Ref.~\onlinecite{Sen2026}, we find two types of terms in the Hamiltonian, one that is quadratic in the fermion operators ($\mathcal{H}_0$) and the other that is quartic in it, {\it i.e.} $\mathcal{H} = \mathcal{H}_0+\hat{V}$. We then employ Hartree-Fock mean field in $\hat{V}$ as $\langle a_{k_1,\lambda_1}^\dagger a_{k_1,\lambda_2} \rangle = \Delta_{\lambda_1,\lambda_2}^{k_1} \neq 0$, where $\langle \mathcal{O}\rangle$ denotes the expectation value of the operator $\mathcal{O}$, evaluated in the ground state. It yields constant energy terms and terms that are quadratic in fermion operators. 
	Finally, $\mathcal{H}$ can be approximated as $\mathcal{H} \approx \mathcal{H}_{\rm eff} = \mathcal{H}_0+\hat{V}_{\rm MF}$, where $\hat{V}_{\rm MF}$ is the sum of constant energy terms and quadratic fermion operator terms.

	\begin{figure}[h]
		\centering     
		\includegraphics[width = \linewidth]{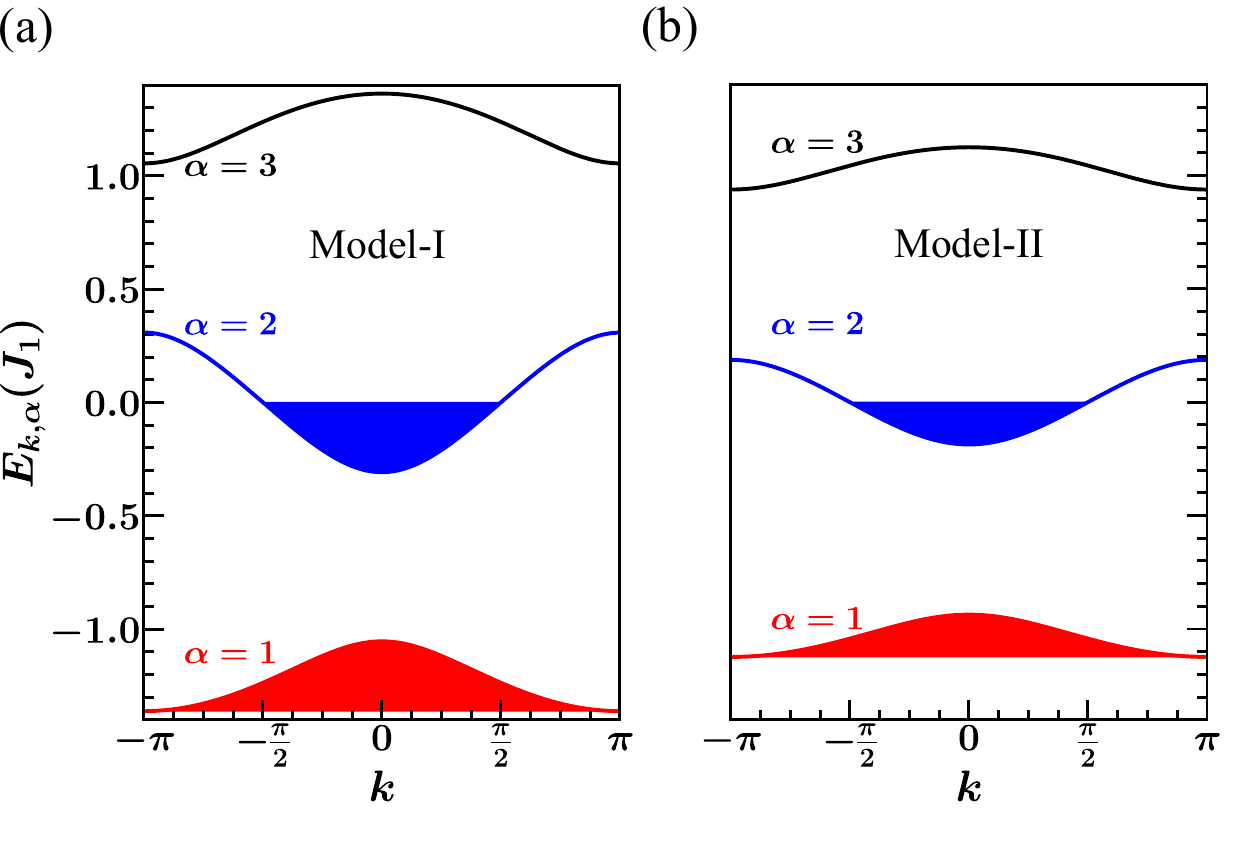} 
		\caption{Eigen energy band dispersions at $\gamma = 0.5$ for (a) model I, and (b) model II. Shaded portions of the bands are filled by fermions in the ground state.}\label{fig:band_dispersion}  
	\end{figure}
	
	 By successively diagonalizing $\mathcal{H}_{\rm eff}$ with the self-consistent evaluation of $\Delta_{\lambda_1,\lambda_2}^{k_1}$, we find 	
	\begin{equation}\label{eq:H_eff}
		{\cal H}_{\rm eff} = \sum_{k,\alpha} E_{k,\alpha} {\cal A}_{k,\alpha}^\dagger {\cal A}_{k,\alpha} + E_0
	\end{equation}
	where $E_0$ denotes constant energy term, and $\mathcal{A}_{k,\alpha}$'s are the renormalized fermionic operators, ${\cal A}_{k,\alpha} = \sum_{\lambda=1}^3 b_{\alpha\lambda,k} a_{k,\lambda}$ in the diagonalized basis with eigen energies $E_{k,\alpha}(\alpha = 1, 2, 3)$. Ortho-normality of the eigenvectors fetches the expression $\sum_{\lambda}  b^\ast_{\alpha\lambda,k} b_{\alpha'\lambda,k} =\delta_{\alpha\alpha'}$. In Fig.~\ref{fig:band_dispersion}, we show energy dispersions of three bands, $E_{k,\alpha}$, at $\gamma = 0.5$ for both the models. Fermion bands disperse more in model-I for the same value of $\gamma$. In the ground state, $\alpha = 1$ band is completely filled, and $\alpha = 2$ band is half-filled {\it i.e.} filled for $\vert k \vert \leq \pi/2$, which leads us to find the ground state wavefunction and its energy as 
	\begin{eqnarray}
		\Psi_{\rm gs} &=& \prod_{\vert k \vert \leq  \pi} {\cal A}_{k,1}^\dagger \prod_{\vert k \vert \leq  \pi/2} {\cal A}_{k,2}^\dagger \vert 0\rangle \label{eq:ground_st_wavefunction} \\
		E_{\rm gs} &=& \frac{E_0}{N} + \frac{1}{2\pi}\int_{-\pi}^\pi E_{k,1} \, dk + \frac{1}{2\pi}\int_{-\pi/2}^{\pi/2} E_{k,2}\, dk \, .\label{eq:ground_st_energy}
	\end{eqnarray} 
	$E_{\rm gs}$ obtained using Eq.~\eqref{eq:ground_st_energy} is found to be very close to the ground state energy of the low-energy effective Hamiltonian in Eq.~\eqref{eq:H_effective_low} calculated using Bethe Ansatz solution\cite{Bethe1931,Hulthen1938}; these respectively are $-0.2560 J_1$ and $-0.2561 J_1$ per spin for $\gamma = 0.2$.  
		The ground state in Eq.~\eqref{eq:ground_st_wavefunction} is a state with zero magnetization that may be explicitly found from Eq.~\eqref{eq:magnetization}.

	

	\section{Thermodynamic Response}\label{sec:thermodynamic_response}
	
	\begin{figure}[h]     
		\centering     
		\includegraphics[width = \linewidth]{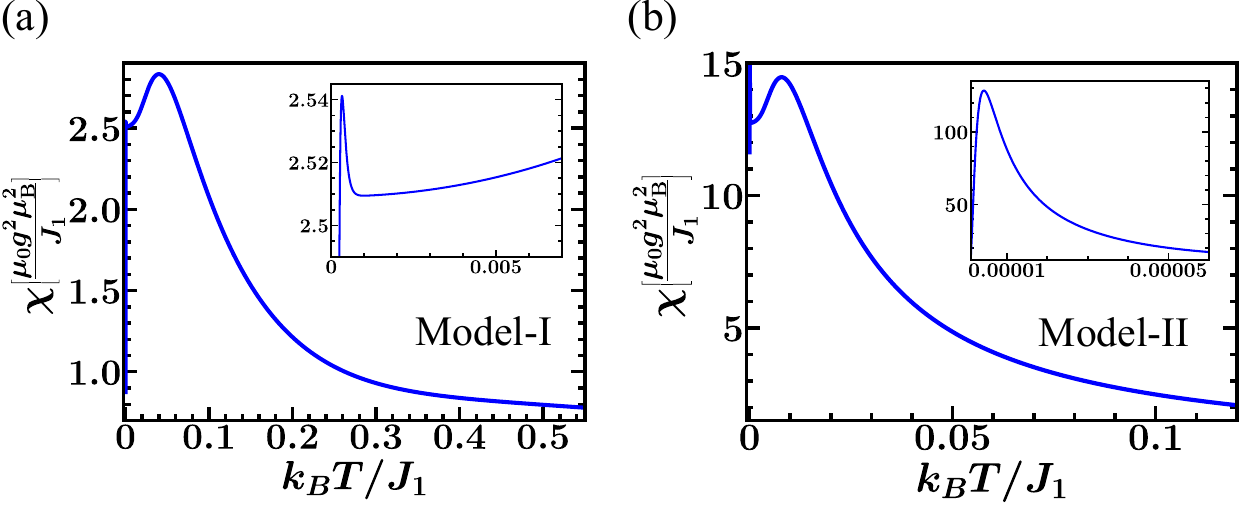}
		\caption{Temperature dependence of Magnetic susceptibility $\chi$ at zero field, calculated at $\gamma = 0.2$ for (a) model-I, and (b) model-II. Insets show the corresponding zoomed-view at low temperatures.}\label{fig:chi}
	\end{figure}
	
   By exploiting the probability of occupying the quantum states in the fermionic bands (Fig.~\ref{fig:band_dispersion}) at a given temperature $T$, one finds the expressions of magnetic susceptibility and specific heat in the absence of magnetic field respectively as	
	\begin{eqnarray}
		\chi &=& \frac{\mu_0}{k_{\rm B}T} g^2 \mu_{\rm B}^2 \sum_{\alpha = 1}^{3} \int_{-\pi}^{\pi} \frac{dk}{2 \pi} f_{k,\alpha}(1-f_{k,\alpha})
	\end{eqnarray}	
	\begin{eqnarray}
		C_{V} = \frac{1}{k_{\rm B}T^2} \sum_{\alpha = 1}^{3} \int_{-\pi}^{\pi} \frac{dk}{2 \pi} E_{k,\alpha}^2f_{k,\alpha}(1-f_{k,\alpha}) 
	\end{eqnarray}
	where Fermi function $f_{k,\alpha} = 1/\big[1+e^{E_{k,\alpha}/k_{\rm B}T}\big]$.

	Figure \ref{fig:chi} shows $\chi$ for both the models.
	Recall that  $\chi$ acquires a peak \cite{Eggert1994,Johnston2000} at $k_{\rm B}T = 0.641J$, where the low-temperature antiferromagnetic correlation sets in for conventional Heisenberg spin-1/2 chain of homogeneous coupling strength $J$. Since the effective low-energy  Hamiltonians (Eqs.~\eqref{eq:H_effective_low} and \eqref{eq:H_effective_low_J1-J1-J2}) resemble a uniform Heisenberg chain with effective coupling to account for the trimerization, similar peaks in $\chi$ for the present systems are also expected respectively at $k_{\rm B}T = 0.057J_1$ and $0.014J_1$ for model-I and II when $\gamma = 0.2$. These expectations are consistent with the ones obtained in our mean-field calculation (see Fig.~\ref{fig:chi}). What was reported as an inflection point\cite{Eggert1994} in the numerical calculation in the conventional Heisenberg model, that appears as peak at a very low temperature upon increasing the resolution of calculation for both the models. The low temperature phase below this critical temperature signifies QSL state because $\chi \to 0$ as $T\to 0$.  
	
\begin{figure}[h]     
		\centering    
		\includegraphics[width = \linewidth]{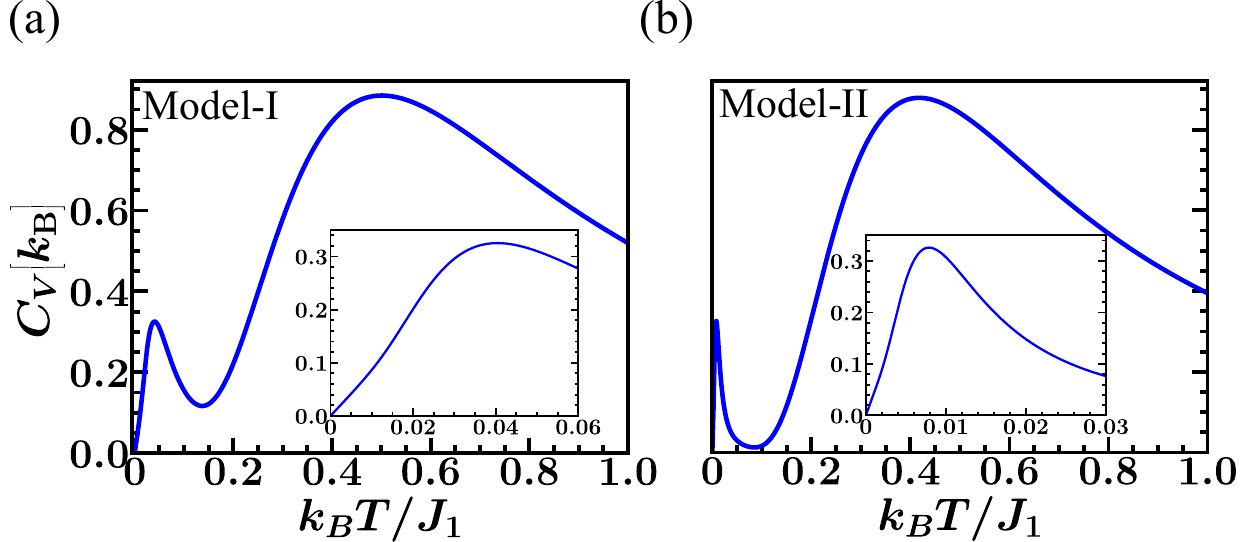}
		\caption{Specific heat $C_V$ at zero field {\it versus} temperature $T$ calculated at $\gamma = 0.2$ for model-I (a), and model-II (b). Zoomed view of the low temperature regions are shown in the insets.}\label{fig:Cv}
	\end{figure}

	 As per the calculation of $C_v$ in the conventional Heisenberg model\cite{Johnston2000}, the expected peaks of $C_v$ for $\gamma = 0.2$ are respectively at  $k_{\rm B}T = 0.044J_1$ and $0.0114J_1$ for models I and II, consistent with our calculation (see Fig.~\ref{fig:Cv}) based on mean-field theory. The peaks in both $\chi$ and $C_v$ further confirm the resemblance of low-energy phenomena with the conventional Heisenberg model. The temperatures at which these peaks occur are consistent with both experimental\cite{Mo2006,Yasui2014,Bera2022} and numerical simulation\cite{Bera2022} findings.
	 In addition, we find another peak in $C_v$ at $k_{\rm B}T = 0.5J_1$ ($0.4J_1$) for the model-I(II). The specific heat increases with temperature when it increases from zero, as more number of unoccupied states can be accessed, but it starts to decrease when no fermionic states in the middle band remain to be accessed, forming a peak at lower temperature. It further starts increasing when temperature can access fermionic states in the top-most band until all the states are accessed, followed by its decrease forming a peak at higher temperatures. 
	 However, this high temperature peak is yet to be observed experimentally.
	 
	

	\section{Magnetization plateau}\label{sec:magnetization}
	
	\begin{figure}[h] 
		\centering     
		\includegraphics[width = \linewidth]{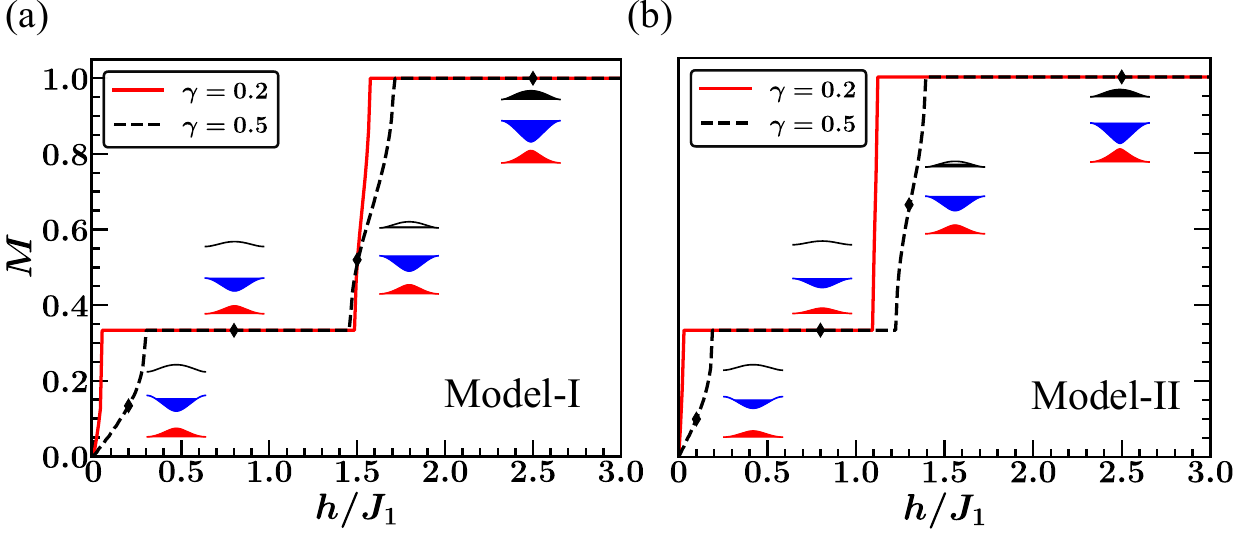}   
		\caption{Magnetization per spin $M$ in the unit of saturated magnetization $M_0$ as a function of $h$ has been shown for $\gamma = 0.2$ (0.5) by the solid (dashed) line at zero temperature for (a) model I, and (b) model II. Four different magnetization region can be identified: $0<M<1/3$, $M = 1/3$, $1/3<M<1$ and $M = 1$. In these four regions, four points have been shown along with the corresponding fermion band filling in the ground state.}\label{fig:magnetization}
	\end{figure}
	

	Upon the application of magnetic field, Eq.~\eqref{eq:full_hamiltonian_J2-J1-J2} modifies to 
	\begin{eqnarray}\label{eq:magnetic:hamiltonian}
		{\cal H}_{\rm II} &=& \sum_{j = 1}^{N}\Big[  J_2 \vec{S}_{j,1}\cdot\vec{S}_{j,2}+J_1\vec{S}_{j,2}\cdot\vec{S}_{j,3}
		+ J_2 \vec{S}_{j,3}\cdot\vec{S}_{j+1,1} \nonumber \\
		&-& h\sum_{\lambda = 1}^{3}S_{j,\lambda}^z\Big]
	\end{eqnarray}
	where, $h = \mu_0 g \mu_{_{\rm B}} H$ and $\mu_0$, $g$ and $\mu_{_{\rm B}}$ denote permeability in free space, Land\'e g factor and Bohr-magneton.  
	In real unit, magnetic field $H(\text{in Tesla}) = 8.637 \times h (\text{in meV})$. Magnetization in Eq.~\eqref{eq:magnetization} can be obtained by counting the number of filled states above the half-filling. A self-consistent mean-field solution of the corresponding Jordan-Wigner transformed\cite{Jordan1928} Hamiltonian provides three energy bands having unfilled states above zero energy. As we increase $h$ from zero, more and more number of fermionic states get filled, and hence one finds an increase in magnetization which may be expressed as	
	\begin{equation}\label{eq:magnetization}
		M = \frac{1}{3N/2}\sum_{j,\lambda} S_{j,\lambda}^z = \frac{1}{3N/2}\Bigg(\sum_{k,\alpha}\mathcal{A}_{k,\alpha}^{\dagger}\mathcal{A}_{k,\alpha}-\frac{3N}{2}\Bigg)\,. 
	\end{equation}
	Figure \ref{fig:magnetization} shows variation of $M$ with $h$ for model II and its comparison with model I \cite{Sen2026}.
	 Magnetization increases from zero until $h=h_1$, where all the states in the $\alpha = 2$ band get filled up. Because of the band gap between $\alpha = 2$ and $\alpha = 3$ bands, a magnetization plateau forms at 1/3 per spin for $h>h_1$ until $h=h_2$ where
	 fermionic states at $\alpha=3$ band start getting populated, resulting an increase of the magnetization again until $h=h_3$ where all the fermionic states become filled and saturation in magnetization is obtained. 
	
	
	As $\alpha = 2$ band for model I is wider than that of the model II for the same $\gamma$ (see Fig.~\ref{fig:band_dispersion}), the magnetic field at which 1/3 magnetization plateau starts to form is higher in model I. The behavior of $M$ {\it versus} $h$ curves for both the models are consistent with numerical\cite{Bera2022,Verkholyak2021} and experimental findings\cite{Hase2006,Bera2022}.

	\begin{figure}[h]    
		\centering     
		\includegraphics[width = \linewidth]{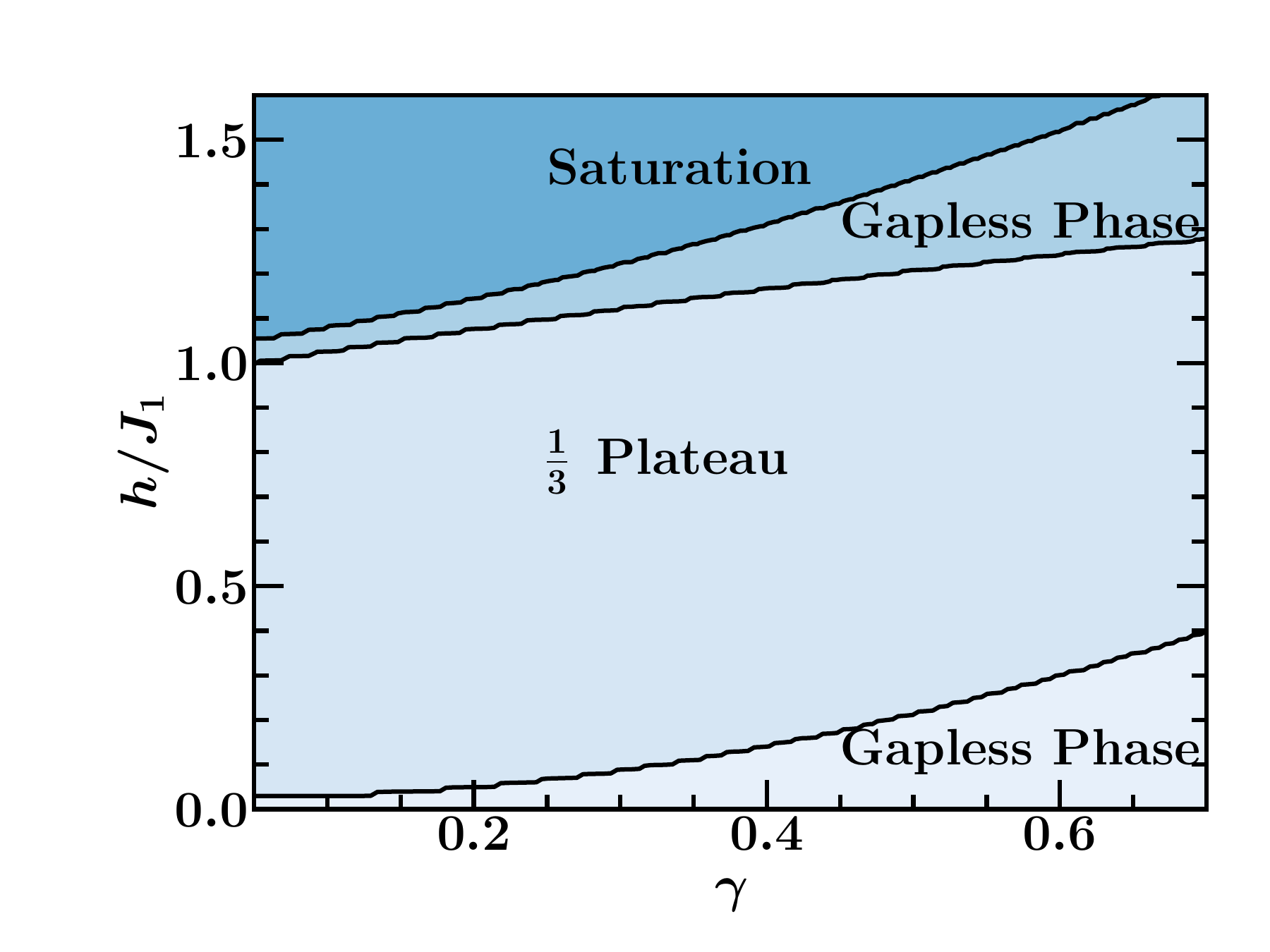}
		\caption{Magnetization phase diagram in the $h$--$\gamma$ parameter space obtained for model II. Variation of $h_1$, $h_2$ and $h_3$ have been shown by three lines (from bottom to top) that separate distinct phases: gapless phase at low magnetic field where magnetization increases steadily with the magnetic field, 1/3 magnetization plateau, second gapless phase at higher magnetic field and saturation magnetization phase.}\label{fig:magnetization_phase_diagram_trimer_dual}
	\end{figure}
	
	 Figure \ref{fig:magnetization_phase_diagram_trimer_dual} shows magnetization phase diagram in the $h$--$\gamma$ parameter space for model II. The lines separating different phases are the curves corresponding to the critical fields $h_1$, $h_2$ and $h_3$, all of which increase with $\gamma$, only exception being  $h_2$ decreases in model-I\cite{Sen2026}. This is because, in presence of magnetic field, the band gap between $\alpha = 2$ and 3 bands increase with $\gamma$, while it decreases for model I. We have confined ourselves to $0.05\le \gamma \le 0.7$ as at very low $\gamma$, fermion bands are almost flat, hindering accurate estimation of the critical field lines, and the mean-field analysis is not valid for $\gamma \gtrsim 0.7$ as shown in Fig.~\ref{fig:gamma_limit}. 
	 The phase diagram (Fig.~\ref{fig:magnetization_phase_diagram_trimer_dual}) is consistent with numerically obtained\cite{Verkholyak2021} phase diagram earlier.

	\section{Fractional Excitations}\label{sec:excitations}
	
	The QSL states are susceptible to producing fractional spin excitations such as spinons\cite{Cloizeaux1962,Yamada1969}. Conventional Heisenberg spin-1/2 chain is one such system. Trimerized spin-1/2 chains can produce higher energy fractional excitations such as doublons and quartons together with low energy spinons of the composite spins of trimers\cite{Cheng2022,Bera2022}. These excitations may be theoretically realized by calculating dynamical spin structure factors defined as 
	\begin{equation}
		\mathcal{P}(\omega, q) = \sum_{m} \Big\lvert \langle \Psi_{m}^{\rm ex} \lvert \mathcal{S}^{z}(q)\vert \Psi_{\rm gs}\rangle \Big\rvert^{2} \delta(\omega-E_{m}^{\rm ex}+E_{\rm gs}) 
	\end{equation}
	where the Fourier-transformed $z$-component of spin operator 
	\begin{equation}	
	\mathcal{S}^z(q) = \frac{1}{\sqrt{3N}} \sum_{j = 1}^{N} \sum_{\lambda = 1}^{3} e^{i q (3(j-1)+\lambda)} S_{j,\lambda}^{z}
     \end{equation} 
 and $m$ labels the different excited states (single particle-hole) given by
  \begin{equation}
 \vert \Psi^{\rm ex} \rangle = \mathcal{A}_{k+3q,\alpha^{\prime}}^{\dagger}\mathcal{A}_{k,\alpha}\vert \Psi_{\rm gs}\rangle
\end{equation} 
with $\alpha^{\prime}(\alpha)$
  being unoccupied(occupied) in the ground state. 
	
	\begin{figure}[h] 
		\centering     
		\includegraphics[width = \linewidth]{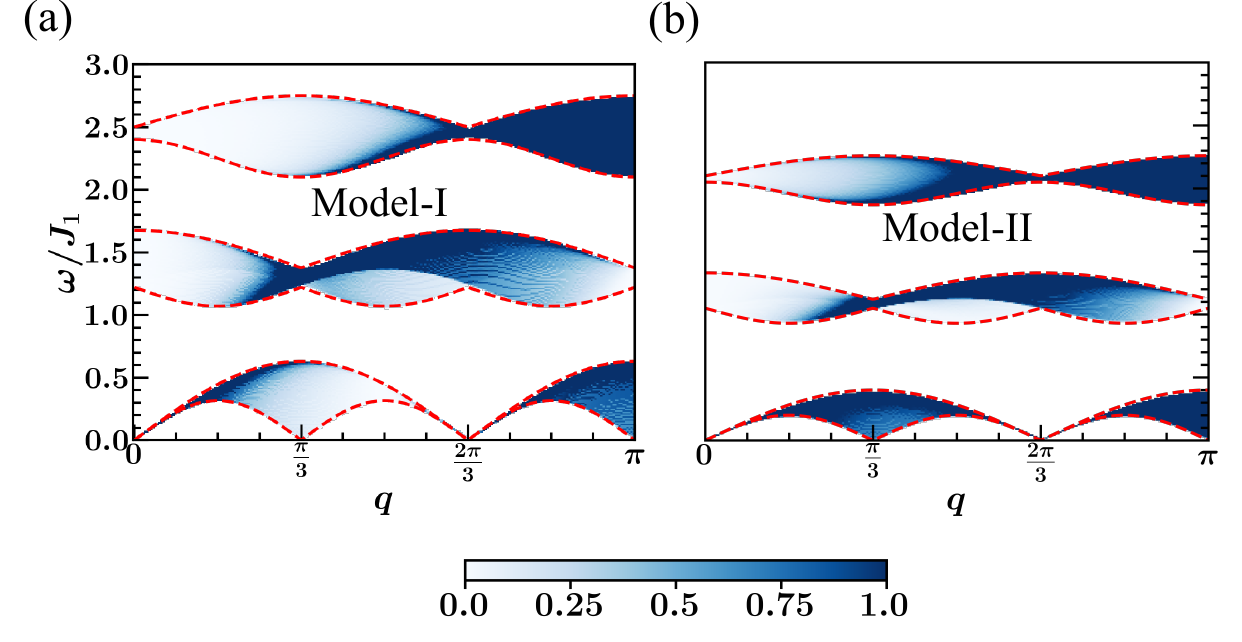}    
		\caption{Dynamical spin structure factor $\mathcal{P}(\omega,q)$ calculated at $\gamma = 0.5$ and zero magnetic field is shown by the color in 0--1 scale for (a) model I, and (b) model II. The red dashed lines have been drawn to highlight the boundaries of the excitation bands. }\label{fig:dsf}
	\end{figure}
	
	Figure \ref{fig:dsf} shows ${\cal P}(\omega,q)$ calculated at $\gamma = 0.5$  as a color mapping for both the models. Three excitations bands have been obtained. The variation of spectral weights with wavenumber $q$ is almost identical in both the models, except some difference in the lowest band where the spectral weight is relatively more for model-II for a range of q around $\pi/3$. The excitation band-widths in model-II are narrower in comparison to model-I  for an identical $\gamma$,
	because eigen energy bands are narrower in model-II (see Fig.~\ref{fig:band_dispersion}).

	 The lowest excitation band in both the models corresponds to particle hole excitation within the eigen band $\alpha =2$ (see Fig.~\ref{fig:band_dispersion}). The functional forms of the lower and upper bounds of this excitation band are exactly same as spinon bands found in \eqref{eq:dispersion_lower_J1-J1-J2},\eqref{eq:dispersion_higher_J1-J1-J2} and \eqref{eq:dispersion_lower},\eqref{eq:dispersion_higher} for the respective models. The corresponding energy coefficients to the dispersions are also very close. Therefore, the lowest bands may be identified as bands for spinon continuum in trimerized spins.

	 With the success of finding correct bands for spinon continuum using the eigen energy bands obtained in mean-field theory, we proceed with obtaining higher energy excitations. The middle excitation band in Fig.~\ref{fig:dsf} corresponds to two types of particle-hole excitations: from $\alpha =2$ to $\alpha=3$ and from $\alpha=1$ to $\alpha=2$ eigen energy bands in Fig.~\ref{fig:band_dispersion}, as the corresponding excitation energy ranges overlap. The lower and upper bounds of the band are traced out with the respective dispersions $\omega_{{\rm II},2}^l = 1.05 J_1-0.12 J_1 \lvert \sin 3q\rvert $
	 and $	\omega_{{\rm II},2}^u = 1.12J_1+0.21 J_1\lvert \cos(3q/2)\rvert$ for model-II.
	 A similar functional dependence of the dispersions are also obtained for model-I in Ref.~\onlinecite{Sen2026}.
	 These higher energy excitations are distinct from lower-energy spinons but analogous to a similar spin-1/2 fractional excitations. These excitations are possibly related to doublon excitations reported earlier\cite{Cheng2022,Bera2022}.

	The highest excitation band emerges for the particle-hole excitations from $\alpha = 1$ to $\alpha =3$ eigen energy bands in Fig.~\ref{fig:band_dispersion}.  
	The lower and upper bounds of the band are traced out with the respective dispersions 
	$ \omega_{{\rm II},3}^l = 1.96J_1+0.09 J_1 \cos (3q)$ and
	 $\omega_{{\rm II},3}^u = 2.1J_1+0.16J_1 \lvert \sin(3q/2)\rvert$ for model-II.  Model-I also provides similar dispersions as reported in Ref.~\onlinecite{Sen2026}. These highest energy excitations are possibly related to quartons as fractional excitations reported earlier\cite{Cheng2022,Bera2022}.

	
	\section{Raman Scattering}\label{sec:raman_intensity}  
	
	For Raman scattering, the relevant Raman operator to these models in the Loudon-Fleury approach\cite{Fleury1968,Brenig1997,Perreault2015} is the inter-trimer interaction,
	\begin{equation}
		\mathcal{R}\sim \sum_{j = 1}^{N} \vec{S}_{j,3}\cdot\vec{S}_{j+1,1}
	\end{equation}
  up to a prefactor which depends on the electric fields of incident and scattered photons, interaction strength, and the lattice vectors (see Appendix~\ref{app:raman_intensity}). Upon conversion into fermionic operators,  we find (see Appendix~\ref{app:raman_intensity})
	Raman operator  ${\cal R}$ consists of two separate terms that respectively generate single particle-hole excitation and a pair of particle-hole excitations. These can be called respectively as one-particle and two-particle processes in Raman scattering. The corresponding excited states are given, respectively, by
		\begin{eqnarray}
		\vert\Psi^{\rm ex,R}_{1p} \rangle &=&\mathcal{A}_{k,\alpha^{\prime}}^{\dagger}\mathcal{A}_{k,\alpha}\vert\Psi_{\rm gs}\rangle  \label{eq:Raman_op_1}\\
		 \vert\Psi^{\rm ex,R}_{2p} \rangle &=&\mathcal{A}_{k^\prime-q,\alpha^{\prime\prime\prime}}^{\dagger}\mathcal{A}_{k^\prime,\alpha^{\prime\prime}}\mathcal{A}_{k+q,\alpha^\prime}^{\dagger}\mathcal{A}_{k,\alpha}\vert\Psi_{\rm gs}\rangle \, . \label{eq:Raman_op_2}
	\end{eqnarray}
	with $\alpha$ and $\alpha^{\prime\prime}$($\alpha^{\prime}$ and $\alpha^{\prime\prime\prime}$) being occupied (unoccupied) bands in the ground state. These suggest that no momentum-transfer occurs in one-particle processes, while momentum-transfer in two-particle processes are opposite in two particle-hole excitations. This is because no net momentum transfer is allowed in Raman scattering.


	 The Raman intensity is then given by 
	\begin{equation}\label{eq:raman_intensity}
		I(\omega) = \sum_{m} \Big\vert\langle\Psi_{m}^{\rm ex,R}\vert\mathcal{R}\vert\Psi_{\rm gs}\rangle\Big\vert^{2}\delta(\omega-E_{m}^{\rm ex,R}+E_{\rm gs}) 
	\end{equation}
	where $\vert \Psi_{m}^{\rm ex,R}\rangle $ represents the excited states in the Raman process and $E_m^{\rm ex,R}$ is the corresponding energy. Here $m$ labels all the possible excited states, both single-particle and two-particle Raman processes (\ref{eq:Raman_op_1} and \ref{eq:Raman_op_2}).

	\begin{figure}[h] 
		\centering      
		\includegraphics[width = \linewidth]{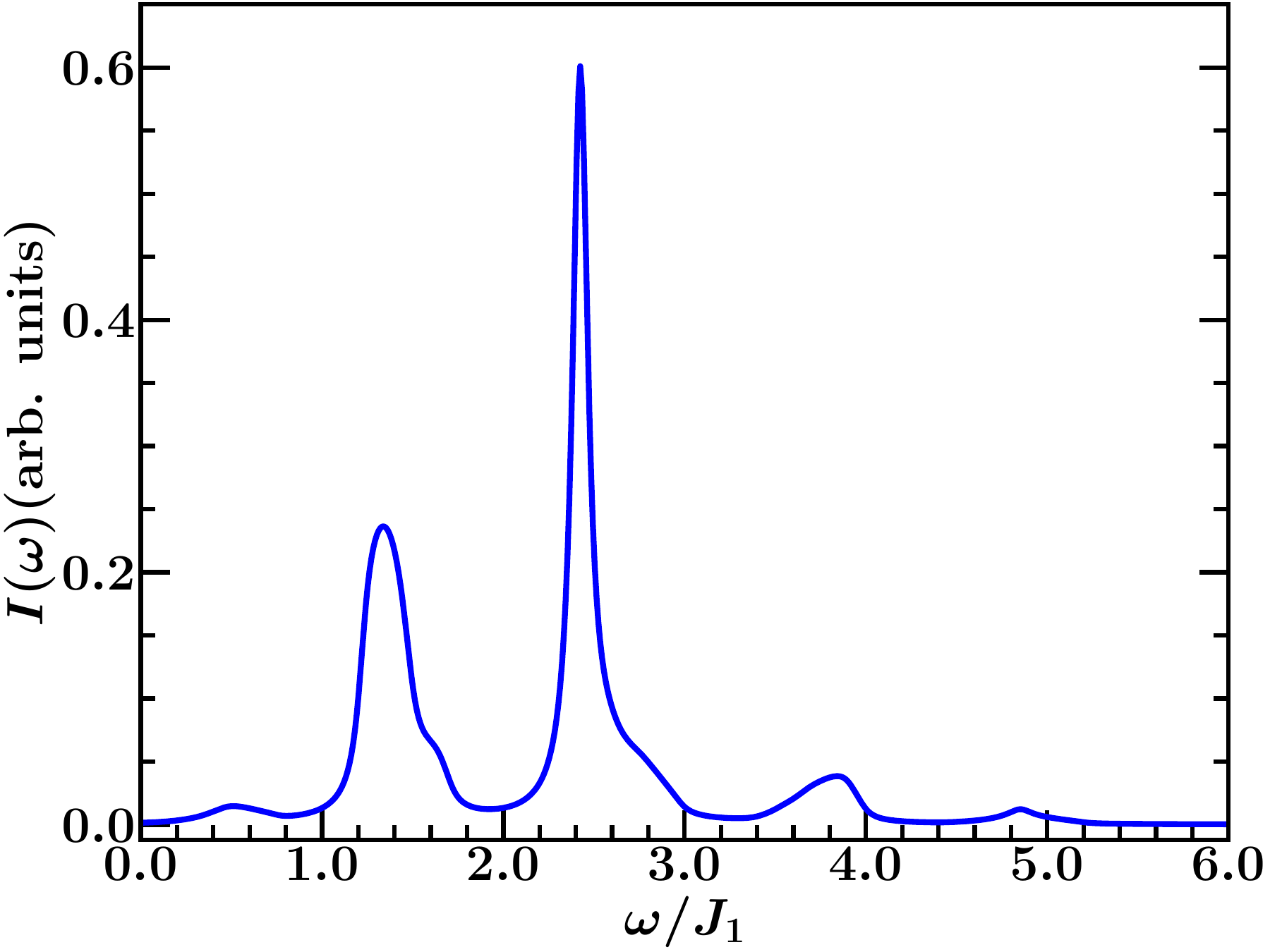}
		\caption{Raman scattering intensity $I$ {\it versus} Raman shift $\omega$ for $\gamma = 0.3$ in model-I at zero temperature and zero magnetic field. All five intensity peaks for various two-particle excitation processes. However, two highest intensity peaks find more contributions from single-particle processes.}\label{fig:raman_intensity}    
	\end{figure}
	
\begin{figure}[h]      
		\centering     
		\includegraphics[width = \linewidth]{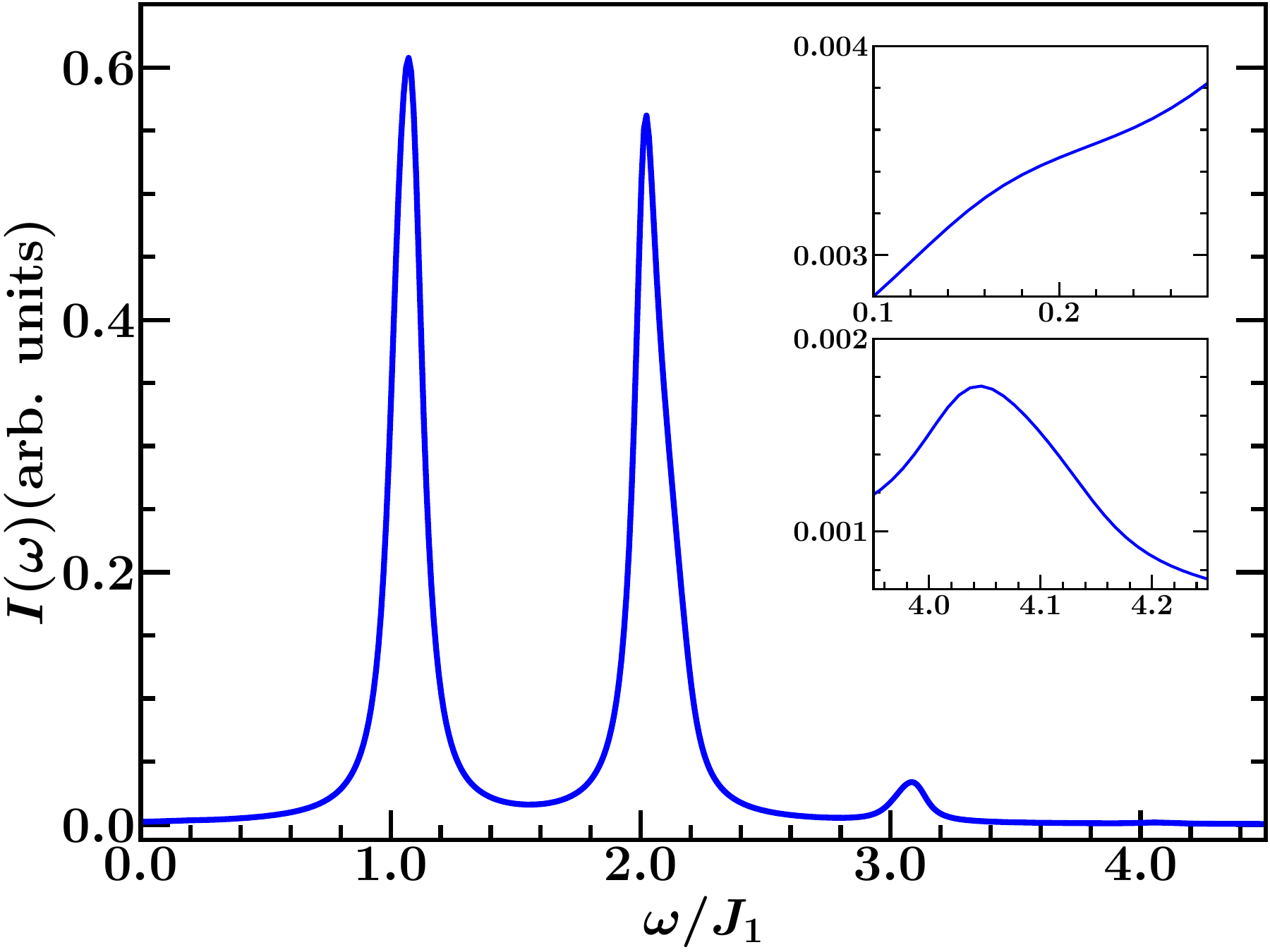}
		\caption{Raman intensity $I$ {\it versus} Raman shift $\omega$ for $\gamma = 0.3$ for model-II. As in Fig.~\ref{fig:raman_intensity}
		 for model-I, five intensity peaks are present. However, the lowest and the highest energy peaks (shown as insets) are invisible for the set resolution.}	\label{fig:raman_intensity_trimer_dual}
	\end{figure}

	We calculate Raman intensity at zero temperature and zero magnetic field using  Eq.~\eqref{eq:raman_intensity}. Figures \ref{fig:raman_intensity} and \ref{fig:raman_intensity_trimer_dual} respectively show $I(\omega)$ for model-I and model-II. Five distinguishable peaks are obtained in the intensity profile. The lowest energy peak emerges due to two particle-hole excitation processes in which $\alpha = \alpha^\prime = \alpha^{\prime\prime} = \alpha^{\prime\prime\prime} = 2$, {\it i.e.}, two intra-band excitations: one with increasing wavenumber and the other with decreasing wavenumber of equal magnitude. The intraband low energy excitations in single particle processes are not allowed as momentum transfer does not occur in Raman scattering. The second lowest energy peak finds primary contributions from two different single particle-hole excitation processes, {\it viz.}, $(\alpha, \alpha^\prime) = (1,2)$ and $(2,3)$,  and minor contributions from four two-particle processes given by $(\alpha,\alpha';\alpha'',\alpha''')= (1,2;2,2)$, $(2,2;1,2)$, $(2,3;2,2)$ and $(2,2;2,3)$, as their excitation energies approximately coincide. The highest intensity peak finds contributions from  one single particle process given by $(\alpha,\alpha') = (1,3)$ and six two-particle processes: $(\alpha,\alpha';\alpha'',\alpha''') = (1,2;1,2)$, $(2,3;2,3)$, $(1,2;2,3)$, $(2,3;1,2)$, $(1,3;2,2)$, and $(2,2;1,3)$ as the corresponding energy transfers are approximately same. 
	Similarly, the second highest energy peak finds contributions only from four two-particle processes:
	$(1,3;1,2)$, $(1,2;1,3)$, $(2,3;1,3)$ and $(1,3;2,3)$.
	The highest energy peak is possible for only one two-particle process $(1,3;1,3)$. The intensity of two peaks are much higher than the rest because these possess contributions from single particle processes as well. Insets of Fig.~\ref{fig:raman_intensity_trimer_dual} show zoomed intensity profiles near two peaks which are invisible in the resolution of primary figure for model II.

		\section{Indirect RIXS Spectra} \label{sec:RIXS}
		
		Unlike Raman scattering process, indirect RIXS process involves transfer of momentum from X-ray to the system. While Raman operator in Loudon-Fleury approach\cite{Fleury1968} involves interactions between spins which are beyond homogeneous nearest neighbor interaction, 
		the relevant operator for indirect RIXS process\cite{Li2025} is
		\begin{equation}\label{eq:rixs_op}
			\mathcal{X}_q = \frac{1}{\sqrt{L-1}}\sum_{j=1}^{L-1} e^{\imath q r_j}\vec{S}_{j}\cdot \vec{S}_{j+1}
			\end{equation}
		involving Fourier transform of the interaction between nearest neighbor spins ($\vec{S}_j$), without referring to their strengths in a chain of length $L$.
		Upon converting the spin operators in Eq.~\eqref{eq:rixs_op} to Fourier-transformed fermion operators, we get two different terms involving single and two particle-hole excitation processes. These refer to the respective excited states 
		\begin{eqnarray}
			\vert\Psi^{\rm ex,X}_{1p} \rangle &=&\mathcal{A}_{k+3q,\alpha^{\prime}}^{\dagger}\mathcal{A}_{k,\alpha}\vert\Psi_{\rm gs}\rangle  \label{eq:ex_state_1}\\ 
			\vert\Psi^{\rm ex,X}_{2p} \rangle &=&\mathcal{A}_{k_3,\alpha^{\prime\prime\prime}}^{\dagger}\mathcal{A}_{k_2,\alpha^{\prime\prime}}\mathcal{A}_{(k_1+k_2-k_3+3q),\alpha^\prime}^{\dagger}\mathcal{A}_{k_1,\alpha}\vert\Psi_{\rm gs}\rangle \, . \nonumber \\ \label{eq:ex_state_2} 
			\end{eqnarray}
		following Eqs.~\eqref{eq:RIXS_op1} and \eqref{eq:RIXS_op2} in Appendix~\ref{app:rixs_operator}.
		 Fermionic bands with indices $\alpha$ and $\alpha^{\prime\prime}$($\alpha^\prime$ and $\alpha^{\prime\prime\prime}$) refer to occupied(unoccupied) bands.
		The corresponding scattering spectra is thus given by  
		\begin{equation}\label{eq:rixs_intensity}
			I(q,\omega) = \sum_{m} \Big\vert\langle\Psi_{m}^{\rm ex,X}\vert\mathcal{X}_q\vert\Psi_{\rm gs}\rangle\Big\vert^{2}\delta(\omega-E_{m}^{\rm ex,X}+E_{\rm gs}) 
		\end{equation}
		where $\vert \Psi_{m}^{\rm ex,X}\rangle $ represents the excited states in the RIXS process and $E_m^{\rm ex,X}$ is the corresponding energy. Here $m$ labels all the possible excited states shown in Eqs.~\eqref{eq:ex_state_1} and \eqref{eq:ex_state_2}.

		\begin{figure}[h]
			\centering    
			\includegraphics[width = \linewidth]{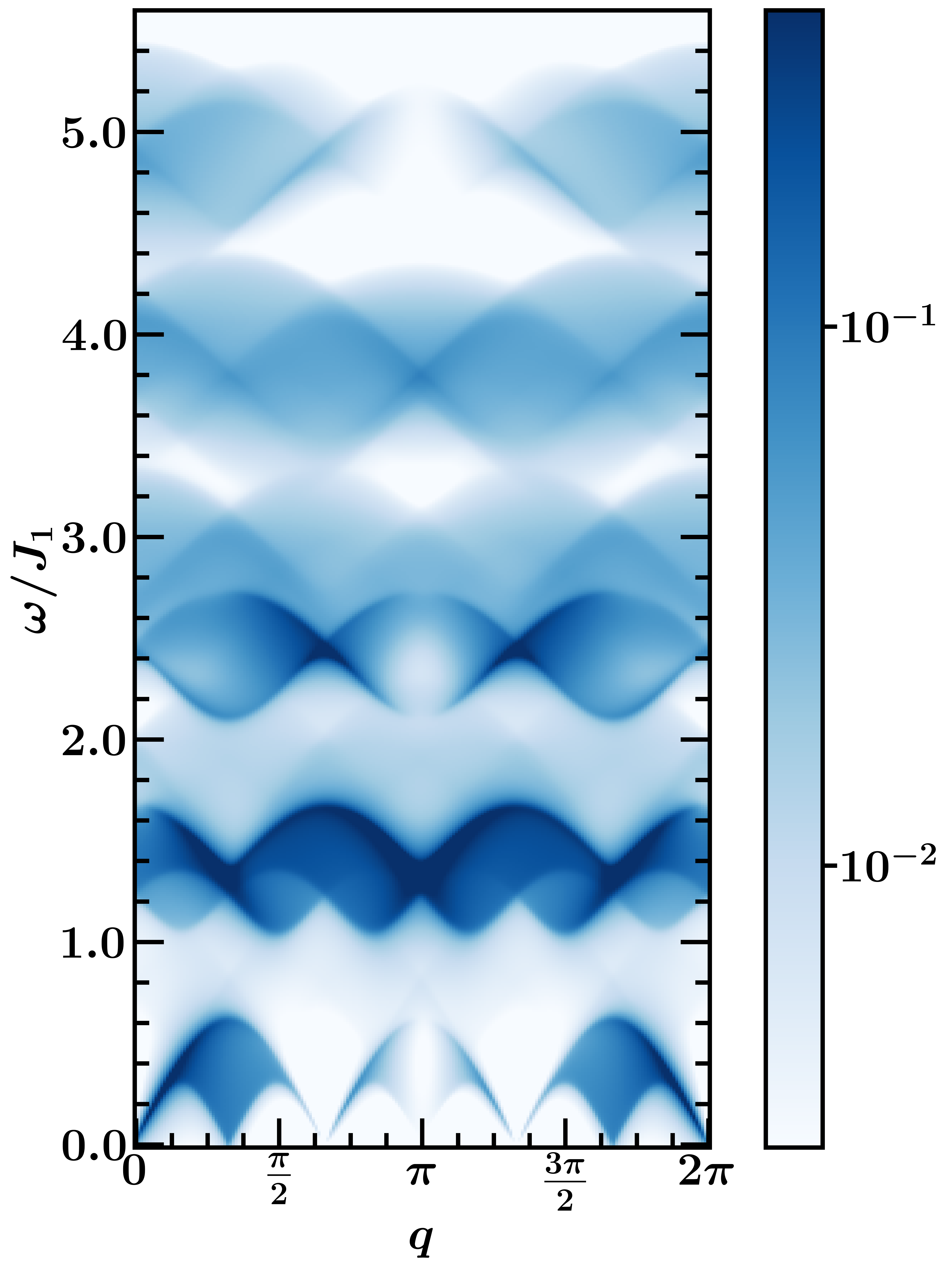}    
			\caption{Indirect RIXS spectrum calculated at $\gamma = 0.5$ for model-I with the spectral weight indicated by the color bar. Five excitation energy bands have been obtained by considering all the possible single and two particle-hole excitation processes allowed by the corresponding RIXS operator.}\label{fig:rixs}
			\end{figure}

\begin{figure}[h]
			\centering    
			\includegraphics[width=\linewidth]{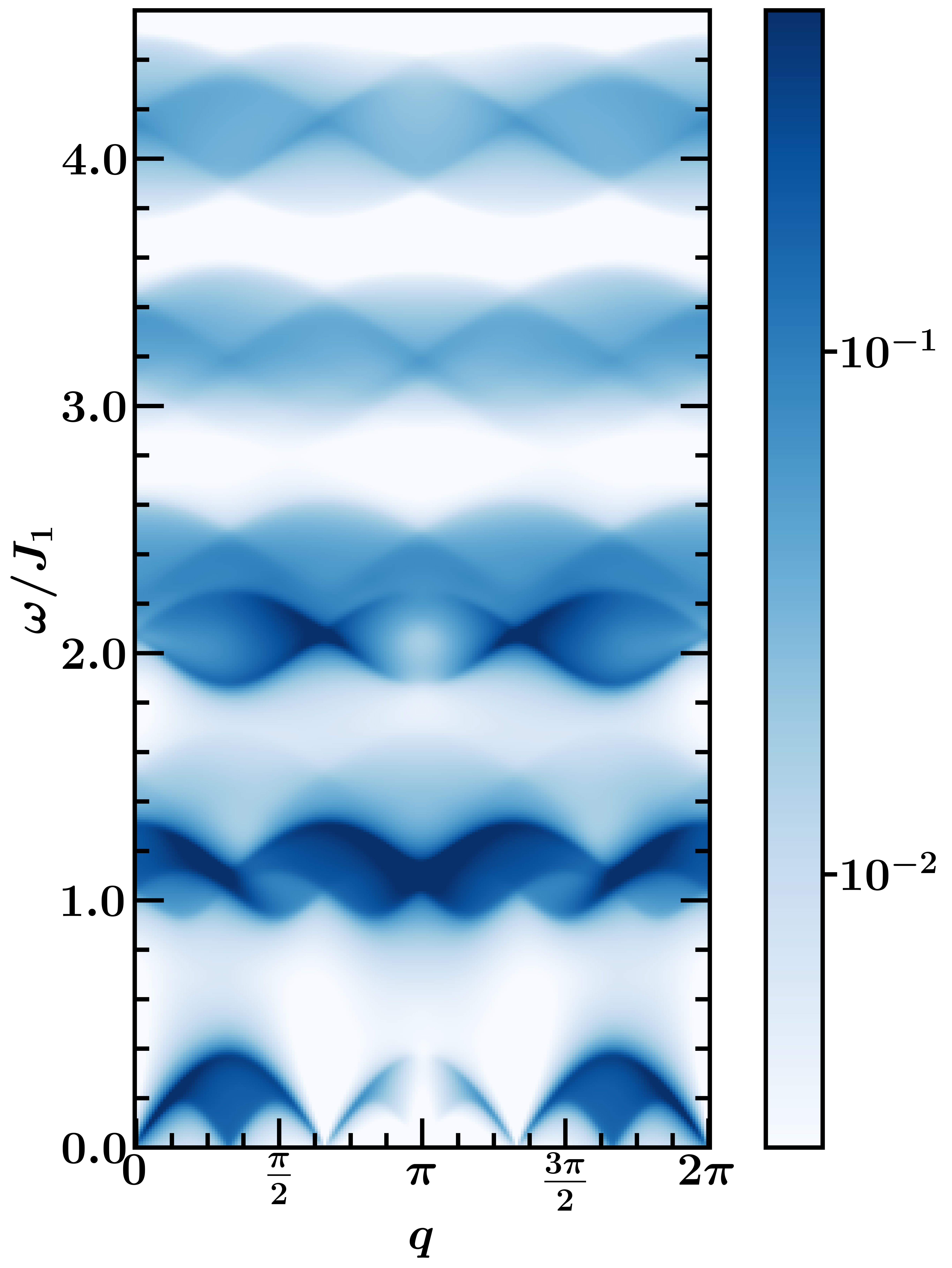}
			\caption{Same as Fig.~\ref{fig:rixs} but for model-II.}\label{fig:rixs_trimer_dual}
		\end{figure}

		    There are twenty possible excitation processes in Eq.~\eqref{eq:rixs_intensity} within our mean-field calculation. In addition to the nineteen processes discussed in case of Raman scattering, an additional single particle-hole excitation process within the band $\alpha =2$ is also possible as finite momentum transfer is allowed for this process. Analogous to five distinguishable peaks in case of Raman spectra, RIXS spectra show (Figs.~\ref{fig:rixs} and \ref{fig:rixs_trimer_dual}) five distinguishable bands. Except for the lowest band, where the single particle-hole excitation process involving $\alpha =2$ also contributes, the types of excitations contributing to the other bands correspond exactly to those responsible for the Raman peaks. As single particle-hole excitations are primarily responsible for three lowest bands in RIXS spectra, the relative weights of intensity are higher in these bands. Some of the bands are more dispersed as they contain more than one type of excitation. As the major contribution to the lowest band arises from single particle-hole excitation processes, the band looks alike to the spinon band found in the spectra of dynamical spin structure factor (see Fig.~\ref{fig:dsf}).
		    The RIXS spectra for model-I obtained using our mean-field calculation(Fig.~\ref{fig:rixs}) agrees quite well with the same obtained by Li {\it et.al.}\cite{Li2025} using density matrix renormalization group.

	\section{Conclusion}\label{sec:conclusion}

	We have performed a comparative study of two types of spin-1/2 trimerized chains relevant, respectively, for Na$_2$Cu$_3$Ge$_4$O$_{12}$ and Cu$_3$(P$_2$O$_6$OH)$_2$ compounds. We have formulated the effective {\it low-energy} Hamiltonian and have found corresponding ground states for the full Hamiltonian and the low-energy excitations as spinons made with the composite spin of a trimer. A self-consistent mean-field theory solution of the Jordan-Wigner transformed full Hamiltonian describes three fermionic bands separated by energy gaps with the ground state being fully filled lowest and the half-filled middle band up to zero energy. An application of magnetic field causes filling of more fermionic states up to zero energy because of the lowering of the band energies. This leads to increase in magnetization with magnetic field, but for the formation of 1/3 magnetization plateau, when two top-most bands remain on the opposite side of zero energy. The temperature dependence of magnetic susceptibility reveals two critical temperatures: One corresponding to transition from paramagnetic phase to antiferromagnetic phase and the other from antiferromagnetic phase to a quantum spin liquid state at low temperatures. Temperature dependence of specific heat demonstrates two peaks: the formation of peak at lower temperature is due to availability of unoccupied states at the middle band followed by an energy gap, and the second peak occurs due to the unfilled states in the top-most band. By exploiting single particle-hole and a pair of particle-hole excitations, we calculate dynamical spin structure factor, Raman scattering intensity, and indirect RIXS. The single particle-hole excitations correspond to fractional excitations, {\it viz.}, spinons, doublons and quartons respectively for lower to higher energies. These excitations are observed in inelastic neutron scattering experiment. Contributions to Raman scattering and indirect RIXS spectra are also mostly due to the single particle-hole excitations which warrant detailed experimental investigations. These experiments will further find the contributions of a pair of particle-hole excitations in terms of weaker peaks in Raman intensity and spectral weights in bands of RIXS spectra.


	\section*{Acknowledgments}
	We thank Diptiman Sen for enlightening discussions. SSM acknowledges support from Anusandhan National Research Foundation(ANRF) grant No ANRF/ARGM/2025/000503/TS.

	\appendix

	\section{Raman Operator}\label{app:raman_intensity}
	
	In the Loudon-Fleury approach, Raman operator is defined as\cite{Fleury1968,Brenig1997,Perreault2015}
	\begin{equation}
		\mathcal{R} = \sum_{i,j} (\vec{E}_{\rm in}\cdot \vec{d}_{ij})(\vec{E}_{\rm out}\cdot \vec{d}_{ij})J_{ij}\vec{S}_{i}\cdot \vec{S}_{j}
	\end{equation}   
	where $\vec{E}_{\rm in}$ and $\vec{E}_{\rm out}$ are the polarization vectors of the incoming and outgoing light, and $\vec{d}_{ij}$ is the vector from site $i$ to site $j$ and $J_{ij}$ is the corresponding spin-exchange energy.
	Therefore, the Raman operator for the trimerized chain in model-I would be,
	\begin{eqnarray}
		\mathcal{R} &=& \Gamma_1 \sum_{j = 1}^{N} J_1 \left(\vec{S}_{j,1}\cdot\vec{S}_{j,2}+\vec{S}_{j,2}\cdot\vec{S}_{j,3}\right)\nonumber \\ &+& \Gamma_2 \sum_{j = 1}^{N}J_2\,\vec{S}_{j,3}\cdot\vec{S}_{j+1,1}
	\end{eqnarray}
	where $\Gamma_1 = (\vec{E}_{\rm in}\cdot \vec{d}_{ij}^{\rm intra})(\vec{E}_{\rm out}\cdot \vec{d}_{ij}^{\rm intra})$ and $\Gamma_2 = (\vec{E}_{\rm in}\cdot \vec{d}_{ij}^{\rm inter})(\vec{E}_{\rm out}\cdot \vec{d}_{ij}^{\rm inter})$ are two different constants due to different bondings, \textit{i.e.} different $\vec{d}_{ij}$'s  in the intra-trimer and the inter-trimer bonds. Finally, $\mathcal{R}$ turns out to be 
	\begin{eqnarray}\label{raman}
		\mathcal{R} &=& \Gamma_1 \sum_{j = 1}^{N}\Big[ J_1 \left(\vec{S}_{j,1}\cdot\vec{S}_{j,2}+\vec{S}_{j,2}\cdot\vec{S}_{j,3}\right) 
		+ J_2 \vec{S}_{j,3}\cdot\vec{S}_{j+1,1}\Big]\nonumber \\
		&+& (\Gamma_2-\Gamma_1)\sum_{j = 1}^{N}J_2\,\vec{S}_{j,3}\cdot\vec{S}_{j+1,1} \, .
	\end{eqnarray}  
	Eq.\eqref{raman} reduces to $\mathcal{R} = \Gamma_1 \mathcal{H}_{\rm I}+(\Gamma_2-\Gamma_1)\sum_{j = 1}^{N}J_2\,\vec{S}_{j,3}\cdot\vec{S}_{j+1,1}$. The first term in ${\cal R}$ contributes to the elastic Rayleigh scattering while the second term contributes to the Raman scattering process. Therefore, Raman operator reduces to 
	\begin{equation}
		\mathcal{R}\sim \sum_{j = 1}^{N} \vec{S}_{j,3}\cdot\vec{S}_{j+1,1} \, . \label{eq:exp_R}
	\end{equation}
	which is proportional only to the inter-trimer part of the original spin Hamiltonian. We ignore proportionality constant as we are interested only in relative intensities of possible Raman peaks and their mode energies. Since ${\cal R}$ depends only on the interaction between third spin of a trimer and first spin of the next trimer, Eq.~\eqref{eq:exp_R} is valid for both model-I and model-II.

	We further express spin operators in terms of fermion operators via Jordan-Wigner transformation\cite{Jordan1928} mentioned in the main text. We then perform Fourier transform followed by re-expression in terms of diagonalized fermionic operators obtained in the self-consistent diagonalization procedure mentioned in the main text. We find ${\cal R}$ consists of two-fermionic and four-fermionic operators given by ${\cal R} = {\cal R}^{1p-1h} + {\cal R}^{2p-2h}$ where
	\begin{widetext}	
		\begin{eqnarray}
			\mathcal{R}^{1p-1h} &\sim& -\frac{1}{2}\sum_{k}\sum_{\alpha = 1}^{2}\sum_{\alpha'>\alpha}\Big[b_{1\alpha,k}^{-1\ast}b_{1\alpha',k}^{-1}+b_{3\alpha,k}^{-1\ast}b_{3\alpha',k}^{-1}
			-e^{ik}b_{1\alpha,k}^{-1\ast}b_{3\alpha',k}^{-1}- e^{-ik}b_{3\alpha,k}^{-1\ast}b_{1\alpha',k}^{-1}\Big]\mathcal{A}_{k,\alpha}^\dagger\mathcal{A}_{k,\alpha'}\label{raman_op2} \\
			\mathcal{R}^{2p-2h} &\sim& \frac{1}{N}\sum_{k ,k^\prime}\sum_{q}\sum_{\alpha,\alpha^\prime}\sum_{\alpha^{\prime\prime},\alpha^{\prime\prime\prime}}b_{3\alpha,k}^{-1\ast}b_{3\alpha^\prime,k+q}^{-1}b_{1\alpha^{\prime\prime},k^\prime}^{-1\ast}b_{1\alpha^{\prime\prime\prime},k^\prime-q}^{-1}e^{iq} \mathcal{A}_{k,\alpha}^{\dagger}\mathcal{A}_{k+q,\alpha^{\prime}}\mathcal{A}_{k^{\prime},\alpha^{\prime\prime}}^{\dagger}\mathcal{A}_{k^{\prime}-q,\alpha^{\prime\prime\prime}} \, .\label{raman_op3}
		\end{eqnarray}
	Here $\alpha$ and $\alpha^{\prime\prime}$($\alpha^\prime$ and $\alpha^{\prime\prime\prime}$) are the occupied (unoccupied) fermionic bands. Expression of Raman operators in Eqs.~\eqref{raman_op2} and \eqref{raman_op3} suggest that Raman scattering process does not exchange momentum. This is in sharp contrast to the inelastic neutron scattering, which probes dynamical spin structure factor.

		
	\section{RIXS Operator}\label{app:rixs_operator}
	
	The appropriate indirect RIXS operator\cite{Li2025} for Heisenberg spin chain is given by
	\begin{equation}
		\mathcal{X}_q = \frac{1}{\sqrt{L-1}}\sum_{j=1}^{L-1} e^{\imath q r_j}\vec{S}_{j}\cdot \vec{S}_{j+1}
	\end{equation}   
	where $L$ is the length of the spin chain.
	For a trimerized chain, this operator turns out to be
	\begin{equation}
		\mathcal{X}_q = \frac{1}{\sqrt{3N-1}}\Big[ \sum_{j=1}^{N}\sum_{\lambda=1}^2 e^{\imath q(3(j-1)+\lambda)}  \vec{S}_{j,\lambda}\cdot \vec{S}_{j,\lambda+1}+\sum_{j = 1}^{N-1}e^{\imath 3qj}\vec{S}_{j,3}\cdot \vec{S}_{j+1,1}\Big]
	\end{equation}	
	which may be written in terms of fermionic operators following Jordan-Wigner transformation\cite{Jordan1928} as
	\begin{eqnarray}\label{eq:RIXS_op}
		\mathcal{X}_q &\sim& \frac{1}{\sqrt{3N-1}}e^{-\imath 3q}\Bigg[\sum_{\lambda = 1}^{2}e^{\imath q\lambda}\Big[\frac{1}{2}\sum_{k}\Big(a_{k,\lambda}^\dagger a_{k+3q,\lambda+1}+a_{k,\lambda+1}^\dagger a_{k+3q,\lambda}-a_{k,\lambda}^\dagger a_{k+3q,\lambda}-a_{k,\lambda+1}^\dagger a_{k+3q,\lambda+1}\Big) \nonumber \\
		&& +\frac{1}{N}\sum_{k_1,k_2,k_3}a_{k_1,\lambda}^\dagger a_{k_1+k_2-k_3+3q,\lambda} a_{k_2,\lambda+1}^\dagger a_{k_3,\lambda+1}\Big]
		+e^{\imath 3q}\Big[\frac{1}{2}\sum_{k}\Big(a_{k,3}^\dagger a_{k+3q,1}e^{-\imath(k+3q)}\nonumber \\
		&&+a_{k,1}^\dagger a_{k+3q,3}e^{\imath k}-a_{k,3}^\dagger a_{k+3q,3}-a_{k,1}^\dagger a_{k+3q,1}e^{-\imath 3q}\Big)+\frac{1}{N}\sum_{k_1,k_2,k_3}a_{k_1,3}^\dagger a_{k_1+k_2-k_3+3q,3} a_{k_2,1}^\dagger a_{k_3,1}\nonumber \\
		&&e^{\imath(k_2-k_3)}\Big]\Bigg].\nonumber \\	
	\end{eqnarray} 
	Rewriting  Eq.\eqref{eq:RIXS_op} in terms of fermionic operators in the diagonalized basis, we find  $ \mathcal{X}_q =  \mathcal{X}_q^{1p-1h} + \mathcal{X}_q^{2p-2h}$ where
	\begin{eqnarray}\label{eq:RIXS_op1}
		\mathcal{X}_q^{1p-1h} &\sim&\frac{1}{\sqrt{3N-1}}e^{-\imath 3q}\sum_{\alpha,\alpha^\prime}\sum_{k}\Bigg[\Bigg\{\sum_{\lambda = 1}^{2}\frac{e^{\imath q \lambda}}{2}\Big(b_{\lambda\alpha,k}^{-1\ast}b_{(\lambda+1)\alpha^\prime,k+3q}^{-1}+b_{(\lambda+1)\alpha,k}^{-1\ast}b_{\lambda\alpha^\prime,k+3q}^{-1}-b_{\lambda\alpha,k}^{-1\ast}b_{\lambda\alpha^\prime,k+3q}^{-1}\nonumber \\
		&&-b_{(\lambda+1)\alpha,k}^{-1\ast}b_{(\lambda+1)\alpha^\prime,k+3q}^{-1}\Big)+\frac{e^{\imath 3q}}{2}\Big(b_{3\alpha,k}^{-1\ast}b_{1\alpha^\prime,k+3q}^{-1}e^{-\imath(k+3q)}+b_{1\alpha,k}^{-1\ast}b_{3\alpha^\prime,k+3q}^{-1}e^{\imath k}-b_{3\alpha,k}^{-1\ast}b_{3\alpha^\prime,k+3q}^{-1}\nonumber \\
		&&-b_{1\alpha,k}^{-1\ast}b_{1\alpha^\prime,k+3q}^{-1}e^{-\imath 3 q}\Big)\Bigg\}\mathcal{A}_{k,\alpha}^\dagger\mathcal{A}_{k+3q,\alpha^\prime}\Bigg] 
	\end{eqnarray}
	which consists of single particle-hole excitation processes with $\alpha(\alpha^\prime)$ being occupied(unoccupied) fermionic bands and 	
	\begin{eqnarray}\label{eq:RIXS_op2}
		\mathcal{X}_q^{2p-2h} &\sim&  \frac{1}{N\sqrt{3N-1}}e^{-\imath 3q} \sum_{\alpha,\alpha^\prime} \sum_{\alpha^{\prime\prime},\alpha^{\prime\prime \prime}} \sum_{k_1,k_2,k_3}\Bigg[\Bigg\{\sum_{\lambda = 1}^{2}e^{\imath q \lambda} b_{\lambda\alpha,k_1}^{-1\ast}b_{\lambda\alpha^\prime,k_1+k_2-k_3+3q}^{-1}b_{(\lambda+1)\alpha^{\prime\prime},k_2}^{-1\ast}b_{(\lambda+1)\alpha^{\prime\prime\prime},k_3}^{-1}\nonumber \\
		&&+e^{\imath 3q} b_{3\alpha,k_1}^{-1\ast}b_{3\alpha^\prime,k_1+k_2-k_3+3q}^{-1}b_{1\alpha^{\prime\prime},k_2}^{-1\ast}b_{1\alpha^{\prime\prime\prime},k_3}^{-1}e^{\imath(k_2-k_3)}\Bigg\}\mathcal{A}_{k_1,\alpha}^\dagger\mathcal{A}_{(k_1+k_2-k_3+3q),\alpha^\prime}\mathcal{A}_{k_2,\alpha^{\prime\prime}}^{\dagger}\mathcal{A}_{k_3,\alpha^{\prime\prime\prime}}\Bigg]\nonumber \\
	\end{eqnarray}
   corresponding to two particle-hole excitation processes with $\alpha$ and $\alpha^{\prime\prime}$($\alpha^\prime$ and $\alpha^{\prime\prime\prime}$) being occupied (unoccupied) fermionic bands.
	
	\end{widetext}


\begin{thebibliography}{38}%
		\makeatletter
		\providecommand \@ifxundefined [1]{%
			\@ifx{#1\undefined}
		}%
		\providecommand \@ifnum [1]{%
			\ifnum #1\expandafter \@firstoftwo
			\else \expandafter \@secondoftwo
			\fi
		}%
		\providecommand \@ifx [1]{%
			\ifx #1\expandafter \@firstoftwo
			\else \expandafter \@secondoftwo
			\fi
		}%
		\providecommand \natexlab [1]{#1}%
		\providecommand \enquote  [1]{``#1''}%
		\providecommand \bibnamefont  [1]{#1}%
		\providecommand \bibfnamefont [1]{#1}%
		\providecommand \citenamefont [1]{#1}%
		\providecommand \href@noop [0]{\@secondoftwo}%
		\providecommand \href [0]{\begingroup \@sanitize@url \@href}%
		\providecommand \@href[1]{\@@startlink{#1}\@@href}%
		\providecommand \@@href[1]{\endgroup#1\@@endlink}%
		\providecommand \@sanitize@url [0]{\catcode `\\12\catcode `\$12\catcode
			`\&12\catcode `\#12\catcode `\^12\catcode `\_12\catcode `\%12\relax}%
		\providecommand \@@startlink[1]{}%
		\providecommand \@@endlink[0]{}%
		\providecommand \url  [0]{\begingroup\@sanitize@url \@url }%
		\providecommand \@url [1]{\endgroup\@href {#1}{\urlprefix }}%
		\providecommand \urlprefix  [0]{URL }%
		\providecommand \Eprint [0]{\href }%
		\providecommand \doibase [0]{https://doi.org/}%
		\providecommand \selectlanguage [0]{\@gobble}%
		\providecommand \bibinfo  [0]{\@secondoftwo}%
		\providecommand \bibfield  [0]{\@secondoftwo}%
		\providecommand \translation [1]{[#1]}%
		\providecommand \BibitemOpen [0]{}%
		\providecommand \bibitemStop [0]{}%
		\providecommand \bibitemNoStop [0]{.\EOS\space}%
		\providecommand \EOS [0]{\spacefactor3000\relax}%
		\providecommand \BibitemShut  [1]{\csname bibitem#1\endcsname}%
		\let\auto@bib@innerbib\@empty
		\bibitem [{\citenamefont {Balents}(2010)}]{Balents2010}%
		\BibitemOpen
		\bibfield  {author} {\bibinfo {author} {\bibfnamefont {L.}~\bibnamefont
				{Balents}},\ }\bibfield  {title} {\bibinfo {title} {Spin liquids in
				frustrated magnets},\ }\href {https://doi.org/10.1038/nature08917} {\bibfield
			{journal} {\bibinfo  {journal} {Nature}\ }\textbf {\bibinfo {volume}
				{464}},\ \bibinfo {pages} {199} (\bibinfo {year} {2010})}\BibitemShut
		{NoStop}%
		\bibitem [{\citenamefont {Savary}\ and\ \citenamefont
			{Balents}(2016)}]{Savary_2017}%
		\BibitemOpen
		\bibfield  {author} {\bibinfo {author} {\bibfnamefont {L.}~\bibnamefont
				{Savary}}\ and\ \bibinfo {author} {\bibfnamefont {L.}~\bibnamefont
				{Balents}},\ }\bibfield  {title} {\bibinfo {title} {Quantum spin liquids: a
				review},\ }\href {https://doi.org/10.1088/0034-4885/80/1/016502} {\bibfield
			{journal} {\bibinfo  {journal} {Rep. Prog. Phys.}\ }\textbf {\bibinfo
				{volume} {80}},\ \bibinfo {pages} {016502} (\bibinfo {year}
			{2016})}\BibitemShut {NoStop}%
		\bibitem [{\citenamefont {Zhou}\ \emph {et~al.}(2017)\citenamefont {Zhou},
			\citenamefont {Kanoda},\ and\ \citenamefont {Ng}}]{Zhou2017}%
		\BibitemOpen
		\bibfield  {author} {\bibinfo {author} {\bibfnamefont {Y.}~\bibnamefont
				{Zhou}}, \bibinfo {author} {\bibfnamefont {K.}~\bibnamefont {Kanoda}},\ and\
			\bibinfo {author} {\bibfnamefont {T.-K.}\ \bibnamefont {Ng}},\ }\bibfield
		{title} {\bibinfo {title} {Quantum spin liquid states},\ }\href
		{https://doi.org/10.1103/RevModPhys.89.025003} {\bibfield  {journal}
			{\bibinfo  {journal} {Rev. Mod. Phys.}\ }\textbf {\bibinfo {volume} {89}},\
			\bibinfo {pages} {025003} (\bibinfo {year} {2017})}\BibitemShut {NoStop}%
		\bibitem [{\citenamefont {Wen}(2017)}]{Wen2017}%
		\BibitemOpen
		\bibfield  {author} {\bibinfo {author} {\bibfnamefont {X.-G.}\ \bibnamefont
				{Wen}},\ }\bibfield  {title} {\bibinfo {title} {Colloquium: Zoo of
				quantum-topological phases of matter},\ }\href
		{https://doi.org/10.1103/RevModPhys.89.041004} {\bibfield  {journal}
			{\bibinfo  {journal} {Rev. Mod. Phys.}\ }\textbf {\bibinfo {volume} {89}},\
			\bibinfo {pages} {041004} (\bibinfo {year} {2017})}\BibitemShut {NoStop}%
		\bibitem [{\citenamefont {Knolle}\ and\ \citenamefont
			{Moessner}(2019)}]{Knolle2019}%
		\BibitemOpen
		\bibfield  {author} {\bibinfo {author} {\bibfnamefont {J.}~\bibnamefont
				{Knolle}}\ and\ \bibinfo {author} {\bibfnamefont {R.}~\bibnamefont
				{Moessner}},\ }\bibfield  {title} {\bibinfo {title} {A field guide to spin
				liquids},\ }\href
		{https://doi.org/https://doi.org/10.1146/annurev-conmatphys-031218-013401}
		{\bibfield  {journal} {\bibinfo  {journal} {Annu. Rev. Condens. Matter.
					Phys.}\ }\textbf {\bibinfo {volume} {10}},\ \bibinfo {pages} {451} (\bibinfo
			{year} {2019})}\BibitemShut {NoStop}%
		\bibitem [{\citenamefont {Broholm}\ \emph {et~al.}(2020)\citenamefont
			{Broholm}, \citenamefont {Cava}, \citenamefont {Kivelson}, \citenamefont
			{Nocera}, \citenamefont {Norman},\ and\ \citenamefont
			{Senthil}}]{Broholm2020}%
		\BibitemOpen
		\bibfield  {author} {\bibinfo {author} {\bibfnamefont {C.}~\bibnamefont
				{Broholm}}, \bibinfo {author} {\bibfnamefont {R.~J.}\ \bibnamefont {Cava}},
			\bibinfo {author} {\bibfnamefont {S.~A.}\ \bibnamefont {Kivelson}}, \bibinfo
			{author} {\bibfnamefont {D.~G.}\ \bibnamefont {Nocera}}, \bibinfo {author}
			{\bibfnamefont {M.~R.}\ \bibnamefont {Norman}},\ and\ \bibinfo {author}
			{\bibfnamefont {T.}~\bibnamefont {Senthil}},\ }\bibfield  {title} {\bibinfo
			{title} {Quantum spin liquids},\ }\href
		{https://doi.org/10.1126/science.aay0668} {\bibfield  {journal} {\bibinfo
				{journal} {Science}\ }\textbf {\bibinfo {volume} {367}},\ \bibinfo {pages}
			{0668} (\bibinfo {year} {2020})}\BibitemShut {NoStop}%
		\bibitem [{\citenamefont {Anderson}(1973)}]{ANDERSON1973}%
		\BibitemOpen
		\bibfield  {author} {\bibinfo {author} {\bibfnamefont {P.}~\bibnamefont
				{Anderson}},\ }\bibfield  {title} {\bibinfo {title} {Resonating valence
				bonds: A new kind of insulator?},\ }\href
		{https://doi.org/https://doi.org/10.1016/0025-5408(73)90167-0} {\bibfield
			{journal} {\bibinfo  {journal} {Mater. Res. Bull.}\ }\textbf {\bibinfo
				{volume} {8}},\ \bibinfo {pages} {153} (\bibinfo {year} {1973})}\BibitemShut
		{NoStop}%
		\bibitem [{\citenamefont {Yang}\ \emph {et~al.}(1993)\citenamefont {Yang},
			\citenamefont {Warman},\ and\ \citenamefont {Girvin}}]{Yang1993}%
		\BibitemOpen
		\bibfield  {author} {\bibinfo {author} {\bibfnamefont {K.}~\bibnamefont
				{Yang}}, \bibinfo {author} {\bibfnamefont {L.~K.}\ \bibnamefont {Warman}},\
			and\ \bibinfo {author} {\bibfnamefont {S.~M.}\ \bibnamefont {Girvin}},\
		}\bibfield  {title} {\bibinfo {title} {Possible spin-liquid states on the
				triangular and kagom\'e lattices},\ }\href
		{https://doi.org/10.1103/PhysRevLett.70.2641} {\bibfield  {journal} {\bibinfo
				{journal} {Phys. Rev. Lett.}\ }\textbf {\bibinfo {volume} {70}},\ \bibinfo
			{pages} {2641} (\bibinfo {year} {1993})}\BibitemShut {NoStop}%
		\bibitem [{\citenamefont {Kitaev}(2006)}]{KITAEV2006}%
		\BibitemOpen
		\bibfield  {author} {\bibinfo {author} {\bibfnamefont {A.}~\bibnamefont
				{Kitaev}},\ }\bibfield  {title} {\bibinfo {title} {Anyons in an exactly
				solved model and beyond},\ }\href
		{https://doi.org/https://doi.org/10.1016/j.aop.2005.10.005} {\bibfield
			{journal} {\bibinfo  {journal} {Ann. Phys.}\ }\textbf {\bibinfo {volume}
				{321}},\ \bibinfo {pages} {2} (\bibinfo {year} {2006})}\BibitemShut {NoStop}%
		\bibitem [{\citenamefont {Jackeli}\ and\ \citenamefont
			{Khaliullin}(2009)}]{Jackeli2009}%
		\BibitemOpen
		\bibfield  {author} {\bibinfo {author} {\bibfnamefont {G.}~\bibnamefont
				{Jackeli}}\ and\ \bibinfo {author} {\bibfnamefont {G.}~\bibnamefont
				{Khaliullin}},\ }\bibfield  {title} {\bibinfo {title} {Mott insulators in the
				strong spin-orbit coupling limit: From heisenberg to a quantum compass and
				kitaev models},\ }\href {https://doi.org/10.1103/PhysRevLett.102.017205}
		{\bibfield  {journal} {\bibinfo  {journal} {Phys. Rev. Lett.}\ }\textbf
			{\bibinfo {volume} {102}},\ \bibinfo {pages} {017205} (\bibinfo {year}
			{2009})}\BibitemShut {NoStop}%
		\bibitem [{\citenamefont {{Sriram Shastry}}\ and\ \citenamefont
			{Sutherland}(1981)}]{Shastry1981}%
		\BibitemOpen
		\bibfield  {author} {\bibinfo {author} {\bibfnamefont {B.}~\bibnamefont
				{{Sriram Shastry}}}\ and\ \bibinfo {author} {\bibfnamefont {B.}~\bibnamefont
				{Sutherland}},\ }\bibfield  {title} {\bibinfo {title} {Exact ground state of
				a quantum mechanical antiferromagnet},\ }\href
		{https://doi.org/https://doi.org/10.1016/0378-4363(81)90838-X} {\bibfield
			{journal} {\bibinfo  {journal} {Physica B+C}\ }\textbf {\bibinfo {volume}
				{108}},\ \bibinfo {pages} {1069} (\bibinfo {year} {1981})}\BibitemShut
		{NoStop}%
		\bibitem [{\citenamefont {Mermin}\ and\ \citenamefont
			{Wagner}(1966)}]{Mermin1966}%
		\BibitemOpen
		\bibfield  {author} {\bibinfo {author} {\bibfnamefont {N.~D.}\ \bibnamefont
				{Mermin}}\ and\ \bibinfo {author} {\bibfnamefont {H.}~\bibnamefont
				{Wagner}},\ }\bibfield  {title} {\bibinfo {title} {Absence of ferromagnetism
				or antiferromagnetism in one- or two-dimensional isotropic heisenberg
				models},\ }\href {https://doi.org/10.1103/PhysRevLett.17.1133} {\bibfield
			{journal} {\bibinfo  {journal} {Phys. Rev. Lett.}\ }\textbf {\bibinfo
				{volume} {17}},\ \bibinfo {pages} {1133} (\bibinfo {year}
			{1966})}\BibitemShut {NoStop}%
		\bibitem [{\citenamefont {Bethe}(1931)}]{Bethe1931}%
		\BibitemOpen
		\bibfield  {author} {\bibinfo {author} {\bibfnamefont {H.}~\bibnamefont
				{Bethe}},\ }\bibfield  {title} {\bibinfo {title} {Zur theorie der metalle},\
		}\href {https://doi.org/10.1007/BF01341708} {\bibfield  {journal} {\bibinfo
				{journal} {Zeitschrift f{\"u}r Physik}\ }\textbf {\bibinfo {volume} {71}},\
			\bibinfo {pages} {205} (\bibinfo {year} {1931})}\BibitemShut {NoStop}%
		\bibitem [{\citenamefont {Hulth{\'e}n}(1938)}]{Hulthen1938}%
		\BibitemOpen
		\bibfield  {author} {\bibinfo {author} {\bibfnamefont {L.}~\bibnamefont
				{Hulth{\'e}n}},\ }\bibfield  {title} {\bibinfo {title} {{{\"U}ber das
					Austauschproblem eines Kristalles}},\ }\href@noop {} {\bibfield  {journal}
			{\bibinfo  {journal} {Arkiv Mat. Astron. Fysik}\ }\textbf {\bibinfo {volume}
				{26A}},\ \bibinfo {pages} {1} (\bibinfo {year} {1938})}\BibitemShut {NoStop}%
		\bibitem [{\citenamefont {des Cloizeaux}\ and\ \citenamefont
			{Pearson}(1962)}]{Cloizeaux1962}%
		\BibitemOpen
		\bibfield  {author} {\bibinfo {author} {\bibfnamefont {J.}~\bibnamefont {des
					Cloizeaux}}\ and\ \bibinfo {author} {\bibfnamefont {J.~J.}\ \bibnamefont
				{Pearson}},\ }\bibfield  {title} {\bibinfo {title} {Spin-wave spectrum of the
				antiferromagnetic linear chain},\ }\href
		{https://doi.org/10.1103/PhysRev.128.2131} {\bibfield  {journal} {\bibinfo
				{journal} {Phys. Rev.}\ }\textbf {\bibinfo {volume} {128}},\ \bibinfo {pages}
			{2131} (\bibinfo {year} {1962})}\BibitemShut {NoStop}%
		\bibitem [{\citenamefont {Yamada}(1969)}]{Yamada1969}%
		\BibitemOpen
		\bibfield  {author} {\bibinfo {author} {\bibfnamefont {T.}~\bibnamefont
				{Yamada}},\ }\bibfield  {title} {\bibinfo {title} {Fermi-liquid theory of
				linear antiferromagnetic chains},\ }\href
		{https://doi.org/10.1143/PTP.41.880} {\bibfield  {journal} {\bibinfo
				{journal} {Progress of Theoretical Physics}\ }\textbf {\bibinfo {volume}
				{41}},\ \bibinfo {pages} {880} (\bibinfo {year} {1969})}\BibitemShut
		{NoStop}%
		\bibitem [{\citenamefont {Tennant}\ \emph {et~al.}(1995)\citenamefont
			{Tennant}, \citenamefont {Cowley}, \citenamefont {Nagler},\ and\
			\citenamefont {Tsvelik}}]{Tennant1995}%
		\BibitemOpen
		\bibfield  {author} {\bibinfo {author} {\bibfnamefont {D.~A.}\ \bibnamefont
				{Tennant}}, \bibinfo {author} {\bibfnamefont {R.~A.}\ \bibnamefont {Cowley}},
			\bibinfo {author} {\bibfnamefont {S.~E.}\ \bibnamefont {Nagler}},\ and\
			\bibinfo {author} {\bibfnamefont {A.~M.}\ \bibnamefont {Tsvelik}},\
		}\bibfield  {title} {\bibinfo {title} {Measurement of the spin-excitation
				continuum in one-dimensional {${\mathrm{KCuF}}_{3}$} using neutron
				scattering},\ }\href {https://doi.org/10.1103/PhysRevB.52.13368} {\bibfield
			{journal} {\bibinfo  {journal} {Phys. Rev. B}\ }\textbf {\bibinfo {volume}
				{52}},\ \bibinfo {pages} {13368} (\bibinfo {year} {1995})}\BibitemShut
		{NoStop}%
		\bibitem [{\citenamefont {Lake}\ \emph {et~al.}(2005)\citenamefont {Lake},
			\citenamefont {Tennant}, \citenamefont {Frost},\ and\ \citenamefont
			{Nagler}}]{Lake2005}%
		\BibitemOpen
		\bibfield  {author} {\bibinfo {author} {\bibfnamefont {B.}~\bibnamefont
				{Lake}}, \bibinfo {author} {\bibfnamefont {D.~A.}\ \bibnamefont {Tennant}},
			\bibinfo {author} {\bibfnamefont {C.~D.}\ \bibnamefont {Frost}},\ and\
			\bibinfo {author} {\bibfnamefont {S.~E.}\ \bibnamefont {Nagler}},\ }\bibfield
		{title} {\bibinfo {title} {Quantum criticality and universal scaling of a
				quantum antiferromagnet},\ }\href {https://doi.org/10.1038/nmat1327}
		{\bibfield  {journal} {\bibinfo  {journal} {Nature Materials}\ }\textbf
			{\bibinfo {volume} {4}},\ \bibinfo {pages} {329} (\bibinfo {year}
			{2005})}\BibitemShut {NoStop}%
		\bibitem [{\citenamefont {Lake}\ \emph {et~al.}(2010)\citenamefont {Lake},
			\citenamefont {Tsvelik}, \citenamefont {Notbohm}, \citenamefont
			{Alan~Tennant}, \citenamefont {Perring}, \citenamefont {Reehuis},
			\citenamefont {Sekar}, \citenamefont {Krabbes},\ and\ \citenamefont
			{B{\"u}chner}}]{Lake2010}%
		\BibitemOpen
		\bibfield  {author} {\bibinfo {author} {\bibfnamefont {B.}~\bibnamefont
				{Lake}}, \bibinfo {author} {\bibfnamefont {A.~M.}\ \bibnamefont {Tsvelik}},
			\bibinfo {author} {\bibfnamefont {S.}~\bibnamefont {Notbohm}}, \bibinfo
			{author} {\bibfnamefont {D.}~\bibnamefont {Alan~Tennant}}, \bibinfo {author}
			{\bibfnamefont {T.~G.}\ \bibnamefont {Perring}}, \bibinfo {author}
			{\bibfnamefont {M.}~\bibnamefont {Reehuis}}, \bibinfo {author} {\bibfnamefont
				{C.}~\bibnamefont {Sekar}}, \bibinfo {author} {\bibfnamefont
				{G.}~\bibnamefont {Krabbes}},\ and\ \bibinfo {author} {\bibfnamefont
				{B.}~\bibnamefont {B{\"u}chner}},\ }\bibfield  {title} {\bibinfo {title}
			{Confinement of fractional quantum number particles in a condensed-matter
				system},\ }\href {https://doi.org/10.1038/nphys1462} {\bibfield  {journal}
			{\bibinfo  {journal} {Nature Physics}\ }\textbf {\bibinfo {volume} {6}},\
			\bibinfo {pages} {50} (\bibinfo {year} {2010})}\BibitemShut {NoStop}%
		\bibitem [{\citenamefont {Zaliznyak}\ \emph {et~al.}(2004)\citenamefont
			{Zaliznyak}, \citenamefont {Woo}, \citenamefont {Perring}, \citenamefont
			{Broholm}, \citenamefont {Frost},\ and\ \citenamefont
			{Takagi}}]{Zaliznyak2004}%
		\BibitemOpen
		\bibfield  {author} {\bibinfo {author} {\bibfnamefont {I.~A.}\ \bibnamefont
				{Zaliznyak}}, \bibinfo {author} {\bibfnamefont {H.}~\bibnamefont {Woo}},
			\bibinfo {author} {\bibfnamefont {T.~G.}\ \bibnamefont {Perring}}, \bibinfo
			{author} {\bibfnamefont {C.~L.}\ \bibnamefont {Broholm}}, \bibinfo {author}
			{\bibfnamefont {C.~D.}\ \bibnamefont {Frost}},\ and\ \bibinfo {author}
			{\bibfnamefont {H.}~\bibnamefont {Takagi}},\ }\bibfield  {title} {\bibinfo
			{title} {Spinons in the strongly correlated copper oxide chains in
				{${\mathrm{S}\mathrm{r}\mathrm{C}\mathrm{u}\mathrm{O}}_{2}$}},\ }\href
		{https://doi.org/10.1103/PhysRevLett.93.087202} {\bibfield  {journal}
			{\bibinfo  {journal} {Phys. Rev. Lett.}\ }\textbf {\bibinfo {volume} {93}},\
			\bibinfo {pages} {087202} (\bibinfo {year} {2004})}\BibitemShut {NoStop}%
		\bibitem [{\citenamefont {Mourigal}\ \emph {et~al.}(2013)\citenamefont
			{Mourigal}, \citenamefont {Enderle}, \citenamefont {Kl{\"o}pperpieper},
			\citenamefont {Caux}, \citenamefont {Stunault},\ and\ \citenamefont
			{R{\o}nnow}}]{Mourigal2013}%
		\BibitemOpen
		\bibfield  {author} {\bibinfo {author} {\bibfnamefont {M.}~\bibnamefont
				{Mourigal}}, \bibinfo {author} {\bibfnamefont {M.}~\bibnamefont {Enderle}},
			\bibinfo {author} {\bibfnamefont {A.}~\bibnamefont {Kl{\"o}pperpieper}},
			\bibinfo {author} {\bibfnamefont {J.-S.}\ \bibnamefont {Caux}}, \bibinfo
			{author} {\bibfnamefont {A.}~\bibnamefont {Stunault}},\ and\ \bibinfo
			{author} {\bibfnamefont {H.~M.}\ \bibnamefont {R{\o}nnow}},\ }\bibfield
		{title} {\bibinfo {title} {Fractional spinon excitations in the quantum
				heisenberg antiferromagnetic chain},\ }\href
		{https://doi.org/10.1038/nphys2652} {\bibfield  {journal} {\bibinfo
				{journal} {Nature Physics}\ }\textbf {\bibinfo {volume} {9}},\ \bibinfo
			{pages} {435} (\bibinfo {year} {2013})}\BibitemShut {NoStop}%
		\bibitem [{\citenamefont {Cheng}\ \emph {et~al.}(2022)\citenamefont {Cheng},
			\citenamefont {Li}, \citenamefont {Xiong}, \citenamefont {Wu}, \citenamefont
			{Sandvik},\ and\ \citenamefont {Yao}}]{Cheng2022}%
		\BibitemOpen
		\bibfield  {author} {\bibinfo {author} {\bibfnamefont {J.-Q.}\ \bibnamefont
				{Cheng}}, \bibinfo {author} {\bibfnamefont {J.}~\bibnamefont {Li}}, \bibinfo
			{author} {\bibfnamefont {Z.}~\bibnamefont {Xiong}}, \bibinfo {author}
			{\bibfnamefont {H.-Q.}\ \bibnamefont {Wu}}, \bibinfo {author} {\bibfnamefont
				{A.~W.}\ \bibnamefont {Sandvik}},\ and\ \bibinfo {author} {\bibfnamefont
				{D.-X.}\ \bibnamefont {Yao}},\ }\bibfield  {title} {\bibinfo {title}
			{Fractional and composite excitations of antiferromagnetic quantum spin
				trimer chains},\ }\href {https://doi.org/10.1038/s41535-021-00416-4}
		{\bibfield  {journal} {\bibinfo  {journal} {npj Quantum Materials}\ }\textbf
			{\bibinfo {volume} {7}},\ \bibinfo {pages} {3} (\bibinfo {year}
			{2022})}\BibitemShut {NoStop}%
		\bibitem [{\citenamefont {Bera}\ \emph {et~al.}(2022)\citenamefont {Bera},
			\citenamefont {Yusuf}, \citenamefont {Saha}, \citenamefont {Kumar},
			\citenamefont {Voneshen}, \citenamefont {Skourski},\ and\ \citenamefont
			{Zvyagin}}]{Bera2022}%
		\BibitemOpen
		\bibfield  {author} {\bibinfo {author} {\bibfnamefont {A.~K.}\ \bibnamefont
				{Bera}}, \bibinfo {author} {\bibfnamefont {S.~M.}\ \bibnamefont {Yusuf}},
			\bibinfo {author} {\bibfnamefont {S.~K.}\ \bibnamefont {Saha}}, \bibinfo
			{author} {\bibfnamefont {M.}~\bibnamefont {Kumar}}, \bibinfo {author}
			{\bibfnamefont {D.}~\bibnamefont {Voneshen}}, \bibinfo {author}
			{\bibfnamefont {Y.}~\bibnamefont {Skourski}},\ and\ \bibinfo {author}
			{\bibfnamefont {S.~A.}\ \bibnamefont {Zvyagin}},\ }\bibfield  {title}
		{\bibinfo {title} {Emergent many-body composite excitations of interacting
				spin-1/2 trimers},\ }\href {https://doi.org/10.1038/s41467-022-34342-1}
		{\bibfield  {journal} {\bibinfo  {journal} {Nature Communications}\ }\textbf
			{\bibinfo {volume} {13}},\ \bibinfo {pages} {6888} (\bibinfo {year}
			{2022})}\BibitemShut {NoStop}%
		\bibitem [{\citenamefont {Cheng}\ \emph {et~al.}(2024)\citenamefont {Cheng},
			\citenamefont {Ning}, \citenamefont {Wu},\ and\ \citenamefont
			{Yao}}]{Cheng2024}%
		\BibitemOpen
		\bibfield  {author} {\bibinfo {author} {\bibfnamefont {J.-Q.}\ \bibnamefont
				{Cheng}}, \bibinfo {author} {\bibfnamefont {Z.-Y.}\ \bibnamefont {Ning}},
			\bibinfo {author} {\bibfnamefont {H.-Q.}\ \bibnamefont {Wu}},\ and\ \bibinfo
			{author} {\bibfnamefont {D.-X.}\ \bibnamefont {Yao}},\ }\bibfield  {title}
		{\bibinfo {title} {Quantum phase transition and composite excitations of
				antiferromagnetic spin trimer chains in a magnetic field},\ }\href
		{https://doi.org/10.1038/s41535-024-00705-8} {\bibfield  {journal} {\bibinfo
				{journal} {npj Quantum Materials}\ }\textbf {\bibinfo {volume} {9}},\
			\bibinfo {pages} {96} (\bibinfo {year} {2024})}\BibitemShut {NoStop}%
		\bibitem [{\citenamefont {Prabhakar}\ \emph {et~al.}(2025)\citenamefont
			{Prabhakar}, \citenamefont {Pal}, \citenamefont {Kumar}, \citenamefont
			{Kumar},\ and\ \citenamefont {Mukherjee}}]{Prabhakar2025}%
		\BibitemOpen
		\bibfield  {author} {\bibinfo {author} {\bibnamefont {Prabhakar}}, \bibinfo
			{author} {\bibfnamefont {S.}~\bibnamefont {Pal}}, \bibinfo {author}
			{\bibfnamefont {U.}~\bibnamefont {Kumar}}, \bibinfo {author} {\bibfnamefont
				{M.}~\bibnamefont {Kumar}},\ and\ \bibinfo {author} {\bibfnamefont
				{A.}~\bibnamefont {Mukherjee}},\ }\bibfield  {title} {\bibinfo {title}
			{Fractionalized excitations and resonant inelastic x-ray spectra in
				frustrated spin-1/2 trimer chains},\ }\href
		{https://doi.org/10.1103/PhysRevB.111.205106} {\bibfield  {journal} {\bibinfo
				{journal} {Phys. Rev. B}\ }\textbf {\bibinfo {volume} {111}},\ \bibinfo
			{pages} {205106} (\bibinfo {year} {2025})}\BibitemShut {NoStop}%
		\bibitem [{\citenamefont {Li}\ \emph {et~al.}(2025)\citenamefont {Li},
			\citenamefont {Cheng}, \citenamefont {Datta},\ and\ \citenamefont
			{Yao}}]{Li2025}%
		\BibitemOpen
		\bibfield  {author} {\bibinfo {author} {\bibfnamefont {J.}~\bibnamefont
				{Li}}, \bibinfo {author} {\bibfnamefont {J.-Q.}\ \bibnamefont {Cheng}},
			\bibinfo {author} {\bibfnamefont {T.}~\bibnamefont {Datta}},\ and\ \bibinfo
			{author} {\bibfnamefont {D.-X.}\ \bibnamefont {Yao}},\ }\bibfield  {title}
		{\bibinfo {title} {Resonant inelastic x-ray scattering spectra of spinon,
				doublon, and quarton excitations of a spin-$\frac{1}{2}$ antiferromagnetic
				heisenberg trimer chain},\ }\href
		{https://doi.org/10.1103/PhysRevB.111.024404} {\bibfield  {journal} {\bibinfo
				{journal} {Phys. Rev. B}\ }\textbf {\bibinfo {volume} {111}},\ \bibinfo
			{pages} {024404} (\bibinfo {year} {2025})}\BibitemShut {NoStop}%
		\bibitem [{\citenamefont {Yasui}\ \emph {et~al.}(2014)\citenamefont {Yasui},
			\citenamefont {Kawamura}, \citenamefont {Kobayashi},\ and\ \citenamefont
			{Sato}}]{Yasui2014}%
		\BibitemOpen
		\bibfield  {author} {\bibinfo {author} {\bibfnamefont {Y.}~\bibnamefont
				{Yasui}}, \bibinfo {author} {\bibfnamefont {Y.}~\bibnamefont {Kawamura}},
			\bibinfo {author} {\bibfnamefont {Y.}~\bibnamefont {Kobayashi}},\ and\
			\bibinfo {author} {\bibfnamefont {M.}~\bibnamefont {Sato}},\ }\bibfield
		{title} {\bibinfo {title} {Magnetic and dielectric properties of
				one-dimensional array of $s=1/2$ linear trimer system
				{Na$_2$Cu$_3$Ge$_4$O$_{12}$}},\ }\href {https://doi.org/10.1063/1.4865776}
		{\bibfield  {journal} {\bibinfo  {journal} {Journal of Applied Physics}\
			}\textbf {\bibinfo {volume} {115}},\ \bibinfo {pages} {17E125} (\bibinfo
			{year} {2014})}\BibitemShut {NoStop}%
		\bibitem [{\citenamefont {Mo}\ \emph {et~al.}(2006)\citenamefont {Mo},
			\citenamefont {Etheredge}, \citenamefont {Hwu},\ and\ \citenamefont
			{Huang}}]{Mo2006}%
		\BibitemOpen
		\bibfield  {author} {\bibinfo {author} {\bibfnamefont {X.}~\bibnamefont
				{Mo}}, \bibinfo {author} {\bibfnamefont {K.~M.~S.}\ \bibnamefont
				{Etheredge}}, \bibinfo {author} {\bibfnamefont {S.-J.}\ \bibnamefont {Hwu}},\
			and\ \bibinfo {author} {\bibfnamefont {Q.}~\bibnamefont {Huang}},\ }\bibfield
		{title} {\bibinfo {title} {New cuprates featuring ladderlike periodic arrays
				of {[Cu$_3$O$_8$]$^{10-}$} trimeric magnetic nanostructures},\ }\href
		{https://doi.org/10.1021/ic060292q} {\bibfield  {journal} {\bibinfo
				{journal} {Inorganic Chemistry}\ }\textbf {\bibinfo {volume} {45}},\ \bibinfo
			{pages} {3478} (\bibinfo {year} {2006})}\BibitemShut {NoStop}%
		\bibitem [{\citenamefont {Sen}\ and\ \citenamefont {Mandal}(2026)}]{Sen2026}%
		\BibitemOpen
		\bibfield  {author} {\bibinfo {author} {\bibfnamefont {S.}~\bibnamefont
				{Sen}}\ and\ \bibinfo {author} {\bibfnamefont {S.~S.}\ \bibnamefont
				{Mandal}},\ }\bibfield  {title} {\bibinfo {title} {Trimerized
				spin-$\frac{1}{2}$ chain: Emergent low-energy hamiltonian, higher-energy
				excitations, and magnetic and thermodynamic responses},\ }\href
		{https://doi.org/10.1103/ztr7-yvyb} {\bibfield  {journal} {\bibinfo
				{journal} {Phys. Rev. B}\ } (\bibinfo {year} {2026})}\BibitemShut {NoStop}%
		\bibitem [{\citenamefont {Jordan}\ and\ \citenamefont
			{Wigner}(1928)}]{Jordan1928}%
		\BibitemOpen
		\bibfield  {author} {\bibinfo {author} {\bibfnamefont {P.}~\bibnamefont
				{Jordan}}\ and\ \bibinfo {author} {\bibfnamefont {E.}~\bibnamefont
				{Wigner}},\ }\bibfield  {title} {\bibinfo {title} {{\"U}ber das paulische
				{\"a}quivalenzverbot},\ }\href {https://doi.org/10.1007/BF01331938}
		{\bibfield  {journal} {\bibinfo  {journal} {Zeitschrift f{\"u}r Physik}\
			}\textbf {\bibinfo {volume} {47}},\ \bibinfo {pages} {631} (\bibinfo {year}
			{1928})}\BibitemShut {NoStop}%
		\bibitem [{\citenamefont {Hase}\ \emph {et~al.}(2006)\citenamefont {Hase},
			\citenamefont {Kohno}, \citenamefont {Kitazawa}, \citenamefont {Tsujii},
			\citenamefont {Suzuki}, \citenamefont {Ozawa}, \citenamefont {Kido},
			\citenamefont {Imai},\ and\ \citenamefont {Hu}}]{Hase2006}%
		\BibitemOpen
		\bibfield  {author} {\bibinfo {author} {\bibfnamefont {M.}~\bibnamefont
				{Hase}}, \bibinfo {author} {\bibfnamefont {M.}~\bibnamefont {Kohno}},
			\bibinfo {author} {\bibfnamefont {H.}~\bibnamefont {Kitazawa}}, \bibinfo
			{author} {\bibfnamefont {N.}~\bibnamefont {Tsujii}}, \bibinfo {author}
			{\bibfnamefont {O.}~\bibnamefont {Suzuki}}, \bibinfo {author} {\bibfnamefont
				{K.}~\bibnamefont {Ozawa}}, \bibinfo {author} {\bibfnamefont
				{G.}~\bibnamefont {Kido}}, \bibinfo {author} {\bibfnamefont {M.}~\bibnamefont
				{Imai}},\ and\ \bibinfo {author} {\bibfnamefont {X.}~\bibnamefont {Hu}},\
		}\bibfield  {title} {\bibinfo {title} {$1/3$ magnetization plateau observed
				in the spin-$1/2$ trimer chain compound
				{${\mathrm{Cu}}_{3}{({\mathrm{P}}_{2}{\mathrm{O}}_{6}\mathrm{O}\mathrm{H})}_{2}$}},\
		}\href {https://doi.org/10.1103/PhysRevB.73.104419} {\bibfield  {journal}
			{\bibinfo  {journal} {Phys. Rev. B}\ }\textbf {\bibinfo {volume} {73}},\
			\bibinfo {pages} {104419} (\bibinfo {year} {2006})}\BibitemShut {NoStop}%
		\bibitem [{\citenamefont {Pal}\ \emph {et~al.}(2025)\citenamefont {Pal},
			\citenamefont {Thakur}, \citenamefont {Nandy},\ and\ \citenamefont
			{Mukherjee}}]{Pal2025}%
		\BibitemOpen
		\bibfield  {author} {\bibinfo {author} {\bibfnamefont {S.}~\bibnamefont
				{Pal}}, \bibinfo {author} {\bibfnamefont {P.}~\bibnamefont {Thakur}},
			\bibinfo {author} {\bibfnamefont {A.~K.}\ \bibnamefont {Nandy}},\ and\
			\bibinfo {author} {\bibfnamefont {A.}~\bibnamefont {Mukherjee}},\ }\bibfield
		{title} {\bibinfo {title} {Emergent quasiparticles \& field-tuned {RIXS}
				spectra in a trimerized spin-1/2 chain}\ }\href
		{https://doi.org/10.48550/arXiv.2505.23208} {10.48550/arXiv.2505.23208}
		(\bibinfo {year} {2025})\BibitemShut {NoStop}%
		\bibitem [{\citenamefont {Fleury}\ and\ \citenamefont
			{Loudon}(1968)}]{Fleury1968}%
		\BibitemOpen
		\bibfield  {author} {\bibinfo {author} {\bibfnamefont {P.~A.}\ \bibnamefont
				{Fleury}}\ and\ \bibinfo {author} {\bibfnamefont {R.}~\bibnamefont
				{Loudon}},\ }\bibfield  {title} {\bibinfo {title} {Scattering of light by
				one- and two-magnon excitations},\ }\href
		{https://doi.org/10.1103/PhysRev.166.514} {\bibfield  {journal} {\bibinfo
				{journal} {Phys. Rev.}\ }\textbf {\bibinfo {volume} {166}},\ \bibinfo {pages}
			{514} (\bibinfo {year} {1968})}\BibitemShut {NoStop}%
		\bibitem [{\citenamefont {Eggert}\ \emph {et~al.}(1994)\citenamefont {Eggert},
			\citenamefont {Affleck},\ and\ \citenamefont {Takahashi}}]{Eggert1994}%
		\BibitemOpen
		\bibfield  {author} {\bibinfo {author} {\bibfnamefont {S.}~\bibnamefont
				{Eggert}}, \bibinfo {author} {\bibfnamefont {I.}~\bibnamefont {Affleck}},\
			and\ \bibinfo {author} {\bibfnamefont {M.}~\bibnamefont {Takahashi}},\
		}\bibfield  {title} {\bibinfo {title} {Susceptibility of the spin 1/2
				heisenberg antiferromagnetic chain},\ }\href
		{https://doi.org/10.1103/PhysRevLett.73.332} {\bibfield  {journal} {\bibinfo
				{journal} {Phys. Rev. Lett.}\ }\textbf {\bibinfo {volume} {73}},\ \bibinfo
			{pages} {332} (\bibinfo {year} {1994})}\BibitemShut {NoStop}%
		\bibitem [{\citenamefont {Johnston}\ \emph {et~al.}(2000)\citenamefont
			{Johnston}, \citenamefont {Kremer}, \citenamefont {Troyer}, \citenamefont
			{Wang}, \citenamefont {Kl\"umper}, \citenamefont {Bud'ko}, \citenamefont
			{Panchula},\ and\ \citenamefont {Canfield}}]{Johnston2000}%
		\BibitemOpen
		\bibfield  {author} {\bibinfo {author} {\bibfnamefont {D.~C.}\ \bibnamefont
				{Johnston}}, \bibinfo {author} {\bibfnamefont {R.~K.}\ \bibnamefont
				{Kremer}}, \bibinfo {author} {\bibfnamefont {M.}~\bibnamefont {Troyer}},
			\bibinfo {author} {\bibfnamefont {X.}~\bibnamefont {Wang}}, \bibinfo {author}
			{\bibfnamefont {A.}~\bibnamefont {Kl\"umper}}, \bibinfo {author}
			{\bibfnamefont {S.~L.}\ \bibnamefont {Bud'ko}}, \bibinfo {author}
			{\bibfnamefont {A.~F.}\ \bibnamefont {Panchula}},\ and\ \bibinfo {author}
			{\bibfnamefont {P.~C.}\ \bibnamefont {Canfield}},\ }\bibfield  {title}
		{\bibinfo {title} {Thermodynamics of spin $s=1/2$ antiferromagnetic uniform
				and alternating-exchange heisenberg chains},\ }\href
		{https://doi.org/10.1103/PhysRevB.61.9558} {\bibfield  {journal} {\bibinfo
				{journal} {Phys. Rev. B}\ }\textbf {\bibinfo {volume} {61}},\ \bibinfo
			{pages} {9558} (\bibinfo {year} {2000})}\BibitemShut {NoStop}%
		\bibitem [{\citenamefont {Verkholyak}\ and\ \citenamefont
			{Stre\ifmmode~\check{c}\else \v{c}\fi{}ka}(2021)}]{Verkholyak2021}%
		\BibitemOpen
		\bibfield  {author} {\bibinfo {author} {\bibfnamefont {T.}~\bibnamefont
				{Verkholyak}}\ and\ \bibinfo {author} {\bibfnamefont {J.}~\bibnamefont
				{Stre\ifmmode~\check{c}\else \v{c}\fi{}ka}},\ }\bibfield  {title} {\bibinfo
			{title} {Modified strong-coupling treatment of a spin-$\frac{1}{2}$
				heisenberg trimerized chain developed from the exactly solved
				ising-heisenberg diamond chain},\ }\href
		{https://doi.org/10.1103/PhysRevB.103.184415} {\bibfield  {journal} {\bibinfo
				{journal} {Phys. Rev. B}\ }\textbf {\bibinfo {volume} {103}},\ \bibinfo
			{pages} {184415} (\bibinfo {year} {2021})}\BibitemShut {NoStop}%
		\bibitem [{\citenamefont {Brenig}(1997)}]{Brenig1997}%
		\BibitemOpen
		\bibfield  {author} {\bibinfo {author} {\bibfnamefont {W.}~\bibnamefont
				{Brenig}},\ }\bibfield  {title} {\bibinfo {title} {Raman scattering from
				frustrated quantum spin chains},\ }\href
		{https://doi.org/10.1103/PhysRevB.56.2551} {\bibfield  {journal} {\bibinfo
				{journal} {Phys. Rev. B}\ }\textbf {\bibinfo {volume} {56}},\ \bibinfo
			{pages} {2551} (\bibinfo {year} {1997})}\BibitemShut {NoStop}%
		\bibitem [{\citenamefont {Perreault}\ \emph {et~al.}(2015)\citenamefont
			{Perreault}, \citenamefont {Knolle}, \citenamefont {Perkins},\ and\
			\citenamefont {Burnell}}]{Perreault2015}%
		\BibitemOpen
		\bibfield  {author} {\bibinfo {author} {\bibfnamefont {B.}~\bibnamefont
				{Perreault}}, \bibinfo {author} {\bibfnamefont {J.}~\bibnamefont {Knolle}},
			\bibinfo {author} {\bibfnamefont {N.~B.}\ \bibnamefont {Perkins}},\ and\
			\bibinfo {author} {\bibfnamefont {F.~J.}\ \bibnamefont {Burnell}},\
		}\bibfield  {title} {\bibinfo {title} {Theory of raman response in
				three-dimensional kitaev spin liquids: Application to $\ensuremath{\beta}$-
				and {$\ensuremath{\gamma}\ensuremath{-}{\mathrm{Li}}_{2}{\mathrm{IrO}}_{3}$}
				compounds},\ }\href {https://doi.org/10.1103/PhysRevB.92.094439} {\bibfield
			{journal} {\bibinfo  {journal} {Phys. Rev. B}\ }\textbf {\bibinfo {volume}
				{92}},\ \bibinfo {pages} {094439} (\bibinfo {year} {2015})}\BibitemShut
		{NoStop}%
	\end{thebibliography}
	
	%

\end{document}